\pdfoutput=1
\documentclass[11pt]{article}

\usepackage{amsmath,amsthm,amsfonts,amssymb}
\usepackage{mathtools}
\usepackage{graphicx}
\usepackage{xcolor}
\usepackage{tikz}
\usetikzlibrary{arrows.meta,decorations.pathreplacing,shapes.geometric}
\usepackage{pgfplots}
\pgfplotsset{compat=1.18}
\usepackage{booktabs}
\usepackage{array}
\usepackage{float}
\usepackage[margin=1in]{geometry}
\usepackage{authblk}
\usepackage{natbib}
\usepackage{enumitem}
\usepackage{setspace}
\usepackage{hyperref}

\hypersetup{
  colorlinks=true,
  linkcolor=blue,
  citecolor=blue,
  urlcolor=blue,
}

\renewcommand{\d}{\,\mathrm{d}}
\newcommand{\dsquare}{\mathop{\square}\displaylimits}
\def\P{\mathbb{P}}
\newcommand{\E}{\mathbb{E}}
\newcommand{\R}{\mathbb{R}}
\newcommand{\one}{\mathbf{1}}
\newcommand{\bm}[1]{\boldsymbol{#1}}
\newcommand{\X}{\mathcal{X}}
\newcommand{\A}{\mathbb{A}}
\newcommand{\Opt}{\mathrm{Opt}}
\newcommand{\Core}{\mathrm{Core}}

\theoremstyle{plain}
\newtheorem{theorem}{Theorem}
\newtheorem{proposition}{Proposition}
\newtheorem{lemma}{Lemma}
\newtheorem{corollary}{Corollary}

\theoremstyle{definition}
\newtheorem{definition}{Definition}

\theoremstyle{definition}
\newtheorem{assumption}{Assumption}

\title{The price of solidarity in transferable-utility games}

\author[1]{Christopher Blier-Wong}
\author[2]{Jean-Gabriel Lauzier}
\author[3]{Andreas Tsanakas}

\affil[1]{Department of Statistical Sciences, University of Toronto, Canada}
\affil[2]{Department of Economics, Memorial University of Newfoundland, Canada}
\affil[3]{Bayes Business School, City St George’s, University of London, London, UK}

\date{\today}

\begin{document}
\maketitle

\begin{abstract}
When people or firms create value together, a set of rules often prescribes how they share the benefits and the costs. These rules are typically simple, transparent, and based on fairness considerations; examples include uniform/proportional pricing and discrimination-free pricing in insurance. However, a given set of rules might generate welfare allocations that are coalitionally unstable: a group of members may receive less than it could obtain by leaving and cooperating on its own, in which case the arrangement shrinks or dissolves. This paper analyzes the most efficient way to make a given allocation coalitionally stable. We consider three approaches: subsidies, relaxing the prescribed division of benefits and costs, or a mixed approach. To do so, we introduce the novel notion of the implementation frontier, which gives the smallest deviation from the prescribed division that keeps every group in the arrangement for a given level of subsidy. We prove that committing a subsidy to the whole arrangement never costs more than topping up individual members after they agree on a division, and that it can cost less. Motivated by insurance, we apply the framework to risk-sharing pools where the regulator prescribes fair premiums. For a pool of employers, we compare the implementation frontiers of actuarially fair, unawareness and discrimination-free pricing rules and determine the subsidy needed to prevent the pool from breaking up. Using this framework, regulators and sponsors can assess whether a fair pricing rule keeps the pool viable for the protected group and how much external subsidy is needed to retain all members.
\end{abstract}


\section{Introduction}\label{sec:intro}

When people or firms create value together, someone must decide how they share the benefits and the costs. Cooperative game theory approaches this decision through coalitional stability. A division is stable when no group of members can do better by leaving and cooperating on its own; such a division is called a \textit{core allocation}. Stable divisions depend on each group's outside options, so they are often complicated and hard to explain to non-specialists. In practice, decision-makers prefer rules that are simple, transparent and fair in some sense, such as a uniform tax rate, a single price for every buyer, or a contribution that ignores some personal characteristics. The game-theoretic concept of coalitional stability concerns whether every group stays in the arrangement, while intuitive notions of fairness typically concern whether members are treated equitably. A fair rule may therefore prescribe a division that some group finds worse than leaving. If that group leaves, the arrangement shrinks or collapses, and the protected members may lose access to it. Keeping the arrangement together then costs something. A sponsor can bear this cost through an outside subsidy, the members can bear it through a deviation from the fair division, or the sponsor and the members can split this cost.

This tension between coalitional stability and fairness arises whenever a group creates value together, a decision-maker prescribes how the members share the benefits and the costs, and members can leave. Consider a soup kitchen and a supermarket that buy food together to obtain a bulk discount. If the two partners split the cost by ability to pay, the supermarket must pay a higher unit price. The supermarket already buys enough to obtain most of the discount on its own, so it may leave and buy alone. The soup kitchen would then lose the bulk discount, which it cannot obtain on its own. What, then, constitutes a fair and coalitionally stable price? More generally, firms in a supply chain must share the gains from cooperation and the cost of protecting key suppliers against disruptions \citep{NagarajanBassok2008,FuSimTeo2018,dong2012managing}, and a dominant buyer may refuse to pay its assigned share. Relatedly, retailers that pool inventory to meet uncertain demand play a Newsvendor Game, which has well-known fairness issues \citep{hartman2000,muller2002}. For instance, a simple rule that splits the inventory cost in proportion to expected demand may charge a retailer with stable demand more than its cost of ordering alone. At the international level, countries that pool climate and disaster risk face the same problem if the least exposed countries must subsidize the most exposed ones through their premiums \citep{worldbank2017sovereign,ciullo2023increasing}.

In this paper, we address two core questions. First, we quantify the cost of fair welfare allocations. For any prescribed welfare allocation, we compute the trade-off between an external subsidy and deviation from that allocation needed to keep every group in the arrangement, so that the resulting allocation is a core allocation. We call this trade-off curve the implementation frontier of the prescribed welfare allocation. Second, we quantify the saving from committing a subsidy to the entire arrangement before members agree on a welfare allocation. Because a member can belong to several blocking coalitions, one dollar of committed subsidy can relax multiple participation constraints at once. Committing a subsidy therefore never costs more than topping up individual members after they agree, and it can cost strictly less. Similarly, along the trade-off curve, an additional dollar of subsidy can reduce the required deviation tolerance by more than one unit when several coalition constraints bind together.

Our motivating application is insurance, where regulators often restrict how premiums may vary with risk, requiring some members with different risks to pay the same premium.
Under this requirement, low-risk members pay for part of high-risk members' losses. Regulators sometimes impose these cross-subsidies to protect a disadvantaged group. If the low-risk members withdraw, the pool shrinks or disappears, and the protected group may lose access to insurance. \citet{cather2023addressing} calls this withdrawal regulatory adverse selection. When fairness requirements apply to a risk-sharing pool, a regulator or governing body must decide how much each member pays, and members must share their losses under these constraints. In our model of such a pool, we call this body the pricing authority. It sets premiums using a pricing rule that maps each member's characteristics to a premium. The economic effect of imposing fairness requirements or cross-subsidies on a voluntary pool remains understudied. To the best of our knowledge, our framework is the first model showing how such requirements affect members' decisions to stay in the pool, and regulators can use it to decide how to implement them.

When no restrictions apply, the pricing authority charges each member according to the best available risk information, a principle in insurance known as actuarial fairness. Actuarial fairness requires that each member's premium depend on all available information about that member's risk characteristics.
Other forms of fairness used in insurance restrict the rating information available to the pricing rule. Regulators may ban a rating factor, limit its impact, restrict a proxy, or require insurers to use only certain rating variables. \citet{xinhuang2024} review these restrictions in the United States, the European Union, and Australia.
For example, European Union rules mandate unisex premiums and benefits in insurance contracts \citep{europeancommission2012}. In the United States, under the Affordable Care Act, premiums for individual and small-group health insurance may vary only by individual or family coverage, rating area, age, and tobacco use \citep{uscode300gg}. States may also impose additional restrictions on how much premiums can differ on the grounds of age or tobacco use \citep{xinhuang2024}. An employer or governing body may also exclude a protected variable that the law allows, for example because using it goes against the organization's values. Whether excluded by law or by choice, a protected variable can still affect prices, since rating variables correlated with it can act as proxies. Under discrimination-free pricing, the pricing authority computes each member's premium under a common reference distribution of the protected variable instead of the member's own status, which removes this indirect effect \citep{lindholm2022}. For further discussion on how admissible rating variables differ across jurisdictions and insurance lines, see \citet{freeshuang2023}, \citet{charpentier2024}, and \citet{fahrenwaldt2024}.

A pricing rule may destabilize a pool because premiums affect how members divide pooling welfare. Depending on how the members divide welfare, they may choose to leave or remain. When members combine their losses and redistribute them, their total cost of bearing risk decreases (due to diversification benefits or changes in risk capacity), and this reduction is the welfare generated by the pool. In risk-sharing, efficient loss allocations minimize the total perceived risk, with the optimal value being the inf-convolution \citep{barrieu2005, jst2008, filipovicsvindland2008, embrechts2018}. However, an efficient loss allocation specifies only how members share losses; premiums determine each member's share of the welfare. Because members can leave a voluntary risk-sharing pool, premiums must be set so that the resulting welfare allocation is a core allocation. In risk sharing, core allocations have been used to study risk redistribution among firms \citep{boonen2017}, risk sharing with a central insurer \citep{boonenchongghossoub2024}, and the entry monotonicity of risk-sharing pools \citep{blierwong2026}.

We examine whether a voluntary risk-sharing pool can retain all its members when a pricing authority sets premiums by a rule subject to fairness requirements, such as premiums based only on permitted rating variables, or discrimination-free premiums. We model the participation problem under prescribed target premiums as a transferable-utility game in which each coalition has a total welfare value that its members can divide among themselves. By construction, an exogenous target premium sets how members divide the total benefit from pooling, thereby defining a welfare allocation that we call the target welfare allocation. The target premiums can be implemented only if this target welfare allocation is in the core. When the target welfare allocation is outside the core, at least one coalition would rather leave, so the pool can shrink and the gains from pooling fall. Two instruments can restore participation. The pricing authority can allow small deviations from the target premiums, deviating from the target welfare allocation, or a sponsor, such as the regulator, can subsidize the pool. We study how to combine these two instruments.

In this setting, the implementation frontier is the function that gives the smallest deviation from the target premiums that keeps every coalition in the pool for each subsidy budget. Each point of the implementation frontier is the least expensive combination of external subsidy and premium deviation that keeps the pool together. When we plot the implementation frontier against the subsidy budget, we obtain a curve that shows the trade-off between external subsidies and relaxing the target premiums. Without a sponsor, the implementation frontier is the amount by which the pricing authority must relax the target for the pool to hold together on its own. With a strict target, the budget at which the implementation frontier reaches zero is the subsidy needed to implement the target. Between these endpoints, the slope of the implementation frontier is the reduction in deviation tolerance from each additional dollar of subsidy. Committing a subsidy to the entire pool before the members agree on a division (the commitment regime) never costs more than topping up individual members after they agree (the top-up regime), and it can cost less, because one payment can keep several coalitions in the pool. Computing the implementation frontier is a linear program, and its solution identifies the members who should receive the subsidy.

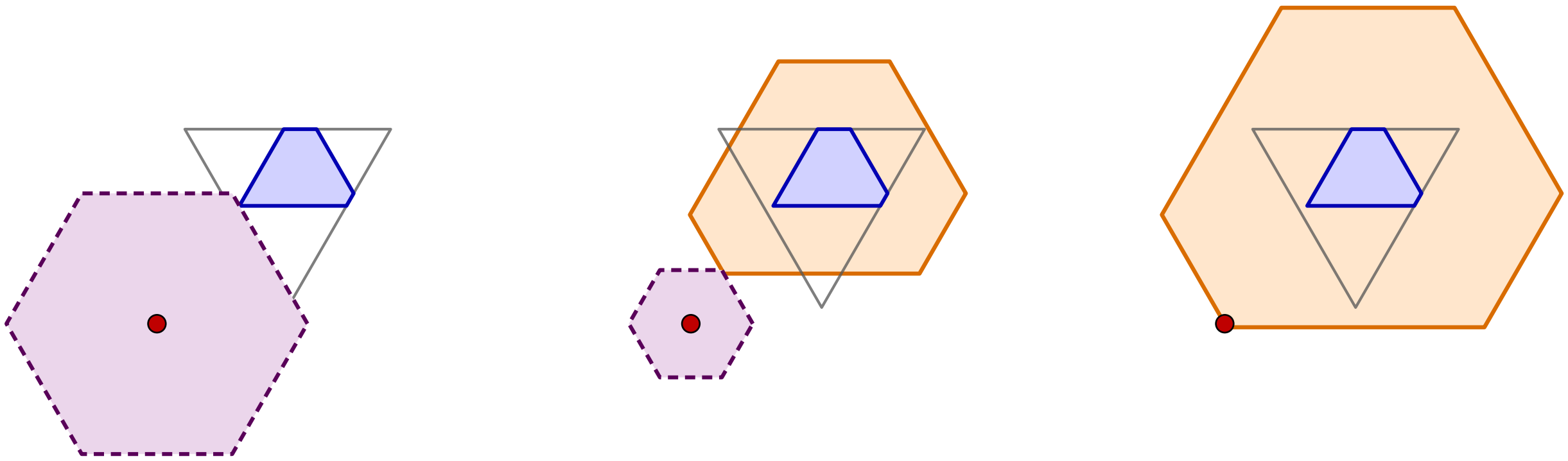
\begin{figure}[ht]
\centering
\begin{tikzpicture}[
  x=1.5cm,
  y=1.5cm,
  original core/.style={draw=blue!70!black,fill=blue!18,line width=1.1pt,line join=round},
  subsidy silhouette/.style={draw=orange!85!black,fill=orange!20,line width=1.2pt,line join=round},
  target neighbourhood/.style={draw=violet!70!black,fill=violet!16,densely dashed,line width=1.15pt,line join=round},
  welfare simplex/.style={draw=gray!70!black,line width=.8pt,line join=round,opacity=.78},
  target/.style={fill=red!75!black,draw=black,line width=.5pt},
  implemented/.style={fill=orange!85!black,draw=black,line width=.5pt},
  panel title/.style={font=\normalsize,anchor=north}
]

\begin{scope}[xshift=0.0cm]
  \clip (-2.02,-1.95) rectangle (1.52,1.36);
  \path[welfare simplex] (-0.707107,0.408248) -- (0.707107,0.408248) -- (0.000000,-0.816497) -- cycle;
  \path[original core] (-0.332340,-0.118392) -- (0.403051,-0.118392) -- (0.452548,-0.032660) -- (0.197990,0.408248) -- (-0.028284,0.408248) -- cycle;
  \path[target neighbourhood] (0.135034,-0.927909) -- (-0.381769,-0.032779) -- (-1.415376,-0.032779) -- (-1.932180,-0.927909) -- (-1.415376,-1.823039) -- (-0.381769,-1.823039) -- cycle;
  \filldraw[target] (-0.898573,-0.927909) circle (2.6pt);
\end{scope}
\node[panel title] at (-0.2500,-2.12) {(a) Relax the target};

\begin{scope}[xshift=5.5cm]
  \clip (-2.02,-1.95) rectangle (1.52,1.36);
  \path[subsidy silhouette] (-0.905097,-0.179629) -- (-0.671751,-0.583795) -- (0.671751,-0.583795) -- (0.989949,-0.032660) -- (0.466690,0.873651) -- (-0.296985,0.873651) -- cycle;
  \path[welfare simplex] (-0.707107,0.408248) -- (0.707107,0.408248) -- (0.000000,-0.816497) -- cycle;
  \path[original core] (-0.332340,-0.118392) -- (0.403051,-0.118392) -- (0.452548,-0.032660) -- (0.197990,0.408248) -- (-0.028284,0.408248) -- cycle;
  \path[target neighbourhood] (-0.473077,-0.927909) -- (-0.685825,-0.559419) -- (-1.111320,-0.559419) -- (-1.324068,-0.927909) -- (-1.111320,-1.296398) -- (-0.685825,-1.296398) -- cycle;
  \filldraw[target] (-0.898573,-0.927909) circle (2.6pt);
\end{scope}
\node[panel title] at (3.4167,-2.12) {(b) Combine both};

\begin{scope}[xshift=11.0cm]
  \clip (-2.02,-1.95) rectangle (1.52,1.36);
  \path[subsidy silhouette] (-1.330592,-0.179629) -- (-0.884499,-0.952285) -- (0.884499,-0.952285) -- (1.415445,-0.032660) -- (0.679438,1.242141) -- (-0.509732,1.242141) -- cycle;
  \path[welfare simplex] (-0.707107,0.408248) -- (0.707107,0.408248) -- (0.000000,-0.816497) -- cycle;
  \path[original core] (-0.332340,-0.118392) -- (0.403051,-0.118392) -- (0.452548,-0.032660) -- (0.197990,0.408248) -- (-0.028284,0.408248) -- cycle;
  \filldraw[target] (-0.898573,-0.927909) circle (2.6pt);
\end{scope}
\node[panel title] at (7.0833,-2.12) {(c) Subsidize the pool};

\end{tikzpicture}
\caption{Divisions of welfare in a pool of three members. Grey: individually rational divisions. Blue: core. Red: target. Purple: target neighbourhood. Orange: subsidy silhouette. Panel (a) relaxes the target, panel (b) combines both instruments, and panel (c) subsidizes the pool.}
\label{fig:intro-instruments}
\end{figure}

Figure~\ref{fig:intro-instruments} illustrates these instruments for a pool of three members. Each point is a division of the pool's welfare. In the grey triangle, every member receives at least the welfare it would have alone, and in the blue core, every member and every coalition is willing to participate. The red target lies outside the core, so some members would rather leave. Relaxing the target enlarges the purple neighbourhood of the target until it reaches the core, as in panel (a). Subsidizing the pool enlarges the orange subsidy silhouette until it contains the target, as in panel (c). In panel (b), we combine the two instruments.

Summarizing, we make three main contributions. First, we propose a framework for implementing a prescribed target welfare allocation in a transferable-utility game, allowing a sponsor to pay members on the condition that the pool stays together. For a fixed welfare allocation, the smallest such payment is the cost of stability of that allocation. We then extend this minimum to every budget and introduce the subsidy silhouette, the set of welfare allocations that a sponsor can stabilize with a given budget.  Second, we define the implementation frontier, which gives the smallest deviation from the target for each given subsidy level. We compute it via linear programming and prove it is convex, continuous, and piecewise linear. We use the dual of this linear program to identify which members should receive subsidies and the rate at which subsidies can replace deviation tolerance. Third, we apply the framework to a health insurance pool among employers, with smoking status and gender as rating variables and gender as the protected variable. We compare the implementation frontiers of three pricing rules: actuarially fair pricing; fairness through unawareness, which bans gender but leaves its proxy effects; and discrimination-free pricing \citep{lindholm2022}, which removes these proxy effects. In this particular setup, removing the proxy effect lowers both the aggregate target premium for women and the subsidy needed for participation. 

\subsection{Literature review}

In this paper, we connect two areas that have developed largely independently. Research on discrimination-free insurance pricing proposes rules that limit how protected characteristics may influence premiums \citep{lindholm2022, cote2025causal, grari2022, huangpesenti2025, boonen2026}, and \citet{cote2027review} review these rules from a statistical perspective. Specifically, \citet{lindholm2026sensitivity} examine demographic unfairness and proxy discrimination, including the normalized $L^2$ distance to the nearest price free from proxy discrimination. Using a different approach, \citet{miaopesenti2026} select the pricing measure closest in relative entropy while preserving conditional expected losses and ensuring that a price generated using a fixed distortion function is not sensitive to the protected covariates. \citet{hansen2026} design tariffs that balance risk adequacy, portfolio coverage and the premium effects on protected groups, and they characterize the group effects that balanced transfers between tariff classes can reach. In each of these papers, the authors either construct premiums that satisfy a fairness criterion or test whether given premiums satisfy one. We take the resulting premiums as starting points, and we examine whether the pool can keep all its members under these premiums. We then determine the subsidy level or deviation tolerance required to keep the pool together. Our analysis applies to any fairness criterion under which the pricing authority prescribes premiums. The literature on cooperative risk sharing has mainly considered the efficient distribution of risks \citep{barrieu2005,jst2008, filipovicsvindland2008, embrechts2018, lauzier2026}. Once the members decide on a risk-sharing loss allocation, they can calculate the premiums (which induce deterministic participation transfers) needed to join or stay in the pool by referring to coalitional stability as defined by the core of the associated game \citep{blierwong2026}. We combine the pricing rules from the fairness literature with the participation test from cooperative game theory.

The most pertinent study to our work is \citet{donahuebarocas2021}, who examine coalitional stability in a risk-sharing pool with two risk classes under two fairness notions, solidarity and actuarial fairness. They ask whether all members stay in the pool under a proposed pricing scheme and identify the most redistributive price that keeps members enrolled, under strong distributional assumptions. By contrast, we allow members to share their total loss efficiently and let each member have different risk levels and preferences. Unlike the price-of-fairness statistic introduced by \citet{bertsimas2011}, which measures the efficiency loss resulting from enforcing fairness in the allocation of divisible resources, our implementation frontier measures an implementation cost, namely the amount of external subsidy that is required and the degree of deviation from the specified target that becomes necessary due to voluntary participation, even if imposing the target itself does not reduce efficiency. \citet{faulhaber1975} checks whether prices involve subsidies by comparing the amount charged to a group with its standalone cost; we perform the same feasibility test for regulated risk-sharing prices by comparing, for each coalition, the required redistribution with the coalition's largest voluntary payment. \citet{maschler1979} study the strong epsilon-core, the set of divisions that remain stable when every proper coalition that leaves must pay the same penalty. This set contains the core. For games with an empty core, \citet[Section~5.2]{bachrach2018} compare the smallest such penalty with the smallest subsidy under which the grand coalition is stable.

\citet{bachrach2009} define the cost of stability of a game as the smallest subsidy to the grand coalition under which the game has a nonempty core. \citet{bejangomez2009} define the smallest total of the nonnegative payments to members that stabilize a given welfare allocation, and they introduce the extended core, the set of welfare allocations for which this smallest total equals the cost of stability of the game. \citet{meir2011} and \citet[Section~5]{bachrach2018} call this smallest total the cost of stability of the welfare allocation. As in these papers, our subsidy raises only the value of the grand coalition. The two settings differ in why the subsidy is needed. These papers study games with an empty core, and the subsidy creates a core. Our game already has a core, but the prescribed prices push the target welfare allocation outside it. We use the subsidy to extend the core until it contains the target. This extension is our subsidy silhouette, the set of welfare allocations whose cost of stability is at most a given budget. The subsidy silhouette generalizes the extended core. The minimum subsidy that implements the target is therefore its cost of stability.

\citet{liu2018} combine a uniform penalty on deviating coalitions with a subsidy to the grand coalition and obtain a convex, piecewise linear trade-off, like our implementation frontier. \citet{liu2024} change the cost parameters behind the coalition values, whereas we take these parameters as given. Without a subsidy, our implementation frontier is the distance from the target to the core. \citet{laplacemermoud2024} locate the face of the core that contains the Euclidean projection of a given allocation onto the core, whereas we measure deviations by their total or largest absolute value, the measures used in regulatory tolerances. Finally, in competitive insurance models with adverse selection, prices determine which risks join the pool \citep{hoy1982,crockersnow1986,dejongferris2006}. We instead fix the membership and assess prescribed premiums.

The paper is structured as follows: in Section \ref{sec:tugame}, we present a particular pricing or cost-sharing objective as a welfare allocation in a transferable-utility game, and we characterize coalition participation through the core. In Section \ref{sec:frontier}, we introduce the subsidy silhouette, the budget-dependent extension of the core that can be achieved with external subsidies, and we define the implementation frontier for a general transferable-utility game. In Section \ref{sec:application} the implementation costs of the actuarially fair, unawareness, and discrimination-free pricing rules are compared when applied to the same pool. We conclude in Section \ref{sec:discussion}.

\section{Fairness targets in a transferable-utility game}\label{sec:tugame}

We consider the implementation problem in the framework of an abstract transferable-utility (TU) game \citep{blierwong2026}. We first examine the welfare achieved by the grand coalition and the side payments used to distribute this welfare among the members. Since utility is transferable, the members can make side payments to one another. Through a side payment, members move welfare between themselves without altering the game or creating extra welfare. The members' right to exit the agreement constrains the possible welfare allocations: the core comprises all ways of dividing the welfare produced by the grand coalition so that no coalition has an incentive to leave. Lastly, a pricing authority (the decision-maker of the introduction) prescribes how the pool's welfare must be distributed among the members, and we measure, one coalition at a time, how much the prescribed welfare allocation falls short of satisfying the participation criterion.

\subsection{The core and side payments}\label{sec:coretransfers}

We begin by introducing the game-theoretic elements that are required for the paper. Let $n\ge2$ and let $N:=\{1,\ldots,n\}$ be the set of members. A TU game $(N,\nu)$ is defined by a characteristic function $\nu:2^N\to\R$ with $\nu(\emptyset)=0$, assigning to each coalition $A\subseteq N$ its total welfare $\nu(A)$ from cooperation. For a proper coalition $A\subsetneq N$, the value $\nu(A)$ is its outside value upon leaving the grand coalition. A welfare allocation is a vector $\bm w=(w_i)_{i\in N}\in\R^n$, where $w_i$ is member $i$'s welfare. For any $\bm v\in\R^n$ and $A\subseteq N$, we write $v(A):=\sum_{i\in A}v_i$. All sums and constraints over proper coalitions exclude $\emptyset$.

To analyze participation, we need at least one stable welfare allocation of $\nu(N)$. By the Bondareva--Shapley theorem, such an allocation exists if and only if the game is balanced. Following \citet{shapley1967}, we call a family of nonnegative weights $(\lambda_A)_{\emptyset\ne A\subseteq N}$ balanced if, for each $i\in N$, the equation $\sum_{\emptyset\ne A\subseteq N:\,i\in A}\lambda_A=1$ holds. The game $(N,\nu)$ is balanced if all balanced families of weights satisfy $\sum_{\emptyset\ne A\subseteq N}\lambda_A\nu(A)\le\nu(N)$. We assume that $(N,\nu)$ is balanced and zero-normalized, meaning $\nu(\{i\})=0$ for all $i\in N$, so individual rationality requires $w_i\ge0$. We gather the efficient self-financing allocations in the baseline efficiency hyperplane
\begin{equation}\label{eq:efficiencyhyperplane}
\mathcal E_0:=\{\bm w\in\R^n:w(N)=\nu(N)\}.
\end{equation}
Members move within $\mathcal E_0$ through zero-sum side payments $\bm d\in\R^n$ with $d(N)=0$, which shift $\bm w\in\mathcal E_0$ to $\bm w+\bm d\in\mathcal E_0$ without changing total welfare or the coalition values $\nu(A)$.

A nonempty proper coalition $A\subsetneq N$ blocks a welfare allocation $\bm w$ if $w(A)<\nu(A)$, since its members can withdraw and strictly improve upon their shares. We collect all welfare vectors that satisfy every proper coalition constraint in the proper coalition stability polyhedron
$$\mathcal P_\nu := \left\{ \bm y\in\R^n: y(A)\ge\nu(A) \text{ for every nonempty proper coalition }A\subsetneq N \right\}.$$
Unlike the core, $\mathcal P_\nu$ imposes no efficiency constraint, which we need in Section~\ref{sec:subsidysilhouette} when an external subsidy raises total welfare above $\nu(N)$. The core consists of the self-financing welfare allocations in $\mathcal P_\nu$:
$$\mathcal C := \Core(\nu) = \mathcal P_\nu\cap\mathcal E_0.$$
Since $(N,\nu)$ is balanced, the Bondareva--Shapley theorem \citep{bondareva1963,shapley1967} guarantees that $\mathcal C$ is nonempty.

\subsection{Target welfare allocations and blocking coalitions}\label{sec:targets}

The pricing authority prescribes a target welfare allocation $\bar{\bm w}\in\mathcal E_0$; the authority can be a regulator, an employer, or a governing body. The authority may prescribe the welfare allocation directly, or it may prescribe how the members share the costs of the pool. In insurance, the authority establishes a self-financing premium vector. The premiums determine how members share the welfare obtained through pooling: if a member's premium goes up by one dollar, that member's welfare falls by one dollar. In Appendix \ref{sec:setup} we derive the relationship between premiums and welfare for risk-sharing pools in which the members evaluate their losses using monetary risk measures. Once the efficient loss allocation is fixed, each premium vector yields a single welfare allocation. Throughout the main part of the text, we assume that the prescribed premiums uniquely determine the target welfare allocation. This assumption fails when the authority accepts several premium vectors or when the pool has several efficient loss allocations. In Appendix~\ref{app:nonunique}, we extend the analysis to both cases. The target may violate the participation constraints listed in $\mathcal P_\nu$ because the authority chooses it for fairness or policy reasons rather than stability. In the following definition, we measure these violations coalition by coalition.

\begin{definition}\label{def:gap}
For every nonempty proper coalition $A\subsetneq N$, define its target implementation gap by $g_A:=\nu(A)-\bar w(A)$. We call a coalition with $g_A>0$ a blocking coalition.
\end{definition}

A positive target implementation gap means that coalition $A$ receives less welfare under the target than its outside value, so the coalition would prefer to exit unless a target deviation or a contingent payment closes the gap. A coalition that leaves is no longer bound by the authority's pricing rule, so it shares its losses efficiently and divides $\nu(A)$ as its members choose (see Appendix~\ref{sec:examplemodel}). The target is in the core precisely when $g_A\le0$ for every nonempty proper coalition $A\subsetneq N$. In this case, the authority can implement its prescription without an external subsidy or premium deviation. In the rest of the paper, we study the case where at least one target implementation gap is positive, in which case at least one coalition leaves without intervention.

\subsection{Target deviations, \texorpdfstring{$\ell^q$}{lq}-balls, and Minkowski sums}\label{sec:deviations}

Suppose now that $\bar{\bm w}$ is not coalitionally stable, and the pricing authority considers allowing small deviations from it, up to a tolerance $\delta\ge0$. We consider two economically meaningful deviations involving zero-sum side payments $\bm d\in\R^n$ with $d(N)=0$.

The first deviation allows side payments of at most $\delta\ge0$ per member, so that $\vert d_i \vert \leq \delta$. Notice that this constraint defines a closed $\ell^\infty$-ball of radius $\delta$ in the hyperplane of zero-sum side payments, denoted by
\begin{equation}\label{eq:balancedballinf}
D_\infty(\delta) := \{\bm d\in\R^n:d(N)=0,\ \lVert\bm d\rVert_\infty\le\delta\}.
\end{equation}
The set of admissible welfare allocations is then a closed $\ell^\infty$-ball around $\bar{\bm w}$ on $\mathcal E_0$, which we denote by $B_\infty(\bar{\bm w},\delta)$ and call the $\ell^\infty$ target neighbourhood. Letting $K\oplus L:=\{\bm k+\bm\ell:\bm k\in K,\ \bm\ell\in L\}$ denote the Minkowski sum of sets $K,L\subseteq\R^n$, we have that $B_\infty(\bar{\bm w},\delta)=\{\bar{\bm w}\} \oplus D_\infty(\delta)$.

Similarly, consider the case where the pricing authority allows side payments totalling at most $\delta/2$, so that for $\bm d^+:=\max\{\bm d,\bm0\}$ (taken componentwise) we have $\sum_{i=1}^n d_i^+\leq \delta/2$. Noticing that $\sum_{i=1}^n d_i^+ = \sum_{i=1}^n d_i^-$ for $\bm d^-:=\max\{-\bm d,\bm0\}$, this constraint defines a closed $\ell^1$-ball of radius $\delta$ in the hyperplane of zero-sum side payments, denoted by
\begin{equation}\label{eq:balancedballone}
D_1(\delta) := \{\bm d\in\R^n:d(N)=0,\ \lVert\bm d\rVert_1\le\delta\}.
\end{equation}
We denote by $B_1(\bar{\bm w},\delta):=\{\bar{\bm w}\}\oplus D_1(\delta)$ the closed $\ell^1$-ball around $\bar{\bm w}$ on $\mathcal E_0$, which we interpret as the $\ell^1$ target neighbourhood of admissible welfare allocations.

For $q\in \{1,\infty\}$, we write $D_q(\delta)$ for the admissible deviations and $B_q(\bar{\bm w},\delta)=\{\bar{\bm w}\}\oplus D_q(\delta)$ for the target neighbourhood. Notice that a welfare allocation $\bm w$ is simultaneously admissible under the $\ell^q$ norm and coalitionally stable if and only if $\bm w\in B_q(\bar{\bm w},\delta)\cap \mathcal{C}$.  The following lemma is a property of Minkowski sums, and its proof is omitted.

\begin{lemma}\label{lem:minkowski}
For $q\in\{1,\infty\}$ and $\delta\ge0$, there exists a welfare allocation $\bm w$ that is simultaneously admissible
under the $\ell^q$ norm and coalitionally stable, that is, $\bm w\in B_q(\bar{\bm w},\delta)\cap\mathcal C$, if and only if
$\bar{\bm w}\in \mathcal C\oplus D_q(\delta)$.
\end{lemma}

The set $\mathcal{C}\oplus D_q(\delta)$ therefore contains all target welfare allocations $\bar{\bm w}$ that can be made coalitionally stable within tolerance $\delta$ under the $\ell^q$ norm.

\section{Contingent subsidies and the implementation frontier}\label{sec:frontier}

When at least one target implementation gap is positive, maintaining participation without deviating from $\bar{\bm w}$ requires an external subsidy from a sponsor contingent on the grand coalition staying intact. We first define the core of the subsidized game and project it back onto $\mathcal E_0$ to obtain the subsidy silhouette, comparing ex ante commitment (the commitment regime) against ex post compensation (the top-up regime). We then compute the minimum subsidy that implements $\bar{\bm w}$, introduce the implementation frontier trading off subsidies against deviation tolerance, and characterize its slope through linear programming duality. Throughout, a pre-subsidy welfare allocation is implementable if the sponsor's external payments render the post-subsidy welfare vector stable without altering the prescribed premiums. We collect the omitted proofs in Appendix~\ref{app:proofs}.

\subsection{Lifted cores and subsidy silhouettes}\label{sec:subsidysilhouette}

We suppose that an external sponsor will agree to pay $\sigma\ge0$ on the condition that the grand coalition both forms and remains intact. A sponsor offers such a subsidy when it values the pool itself, for instance when a government stabilizes a market, an employer maintains a scheme, or a parent organization maintains a mutual arrangement. Paying a coalition that has decided to leave would defeat the sponsor's objective of preserving the pool. A proper coalition $A\subsetneq N$ that decides to leave receives no share of the contingent subsidy, so its outside value remains $\nu(A)$. The value available to the grand coalition is then $\nu(N)+\sigma$. We therefore define the lifted efficiency hyperplane 
$$\mathcal E_\sigma := \{\bm y\in\R^n:y(N)=\nu(N)+\sigma\}$$
 and the subsidized game 
\begin{equation}\label{eq:subsidizedgame}
\nu^\sigma(A)
:=
\begin{cases}
\nu(A),&A\subsetneq N,\\
\nu(N)+\sigma,&A=N,
\end{cases}
\end{equation}
 in which the sponsor gives an external subsidy only if all the members take part in the pool. \citet{bachrach2009} define the cost of stability of $(N,\nu)$ as the smallest $\sigma\ge0$ for which $\nu^\sigma$ has a nonempty core. Our game is balanced, so this cost is zero.

The core of the subsidized game lies on the lifted hyperplane: 
\begin{equation}\label{eq:subsidizedcore}
\mathcal C^\sigma
:=
\Core(\nu^\sigma)
=
\mathcal P_\nu\cap\mathcal E_\sigma.
\end{equation}
Because the subsidy is contingent on the grand coalition, it shifts the efficiency hyperplane from $\mathcal E_0$ to $\mathcal E_\sigma$ while leaving every face of $\mathcal P_\nu$ fixed.

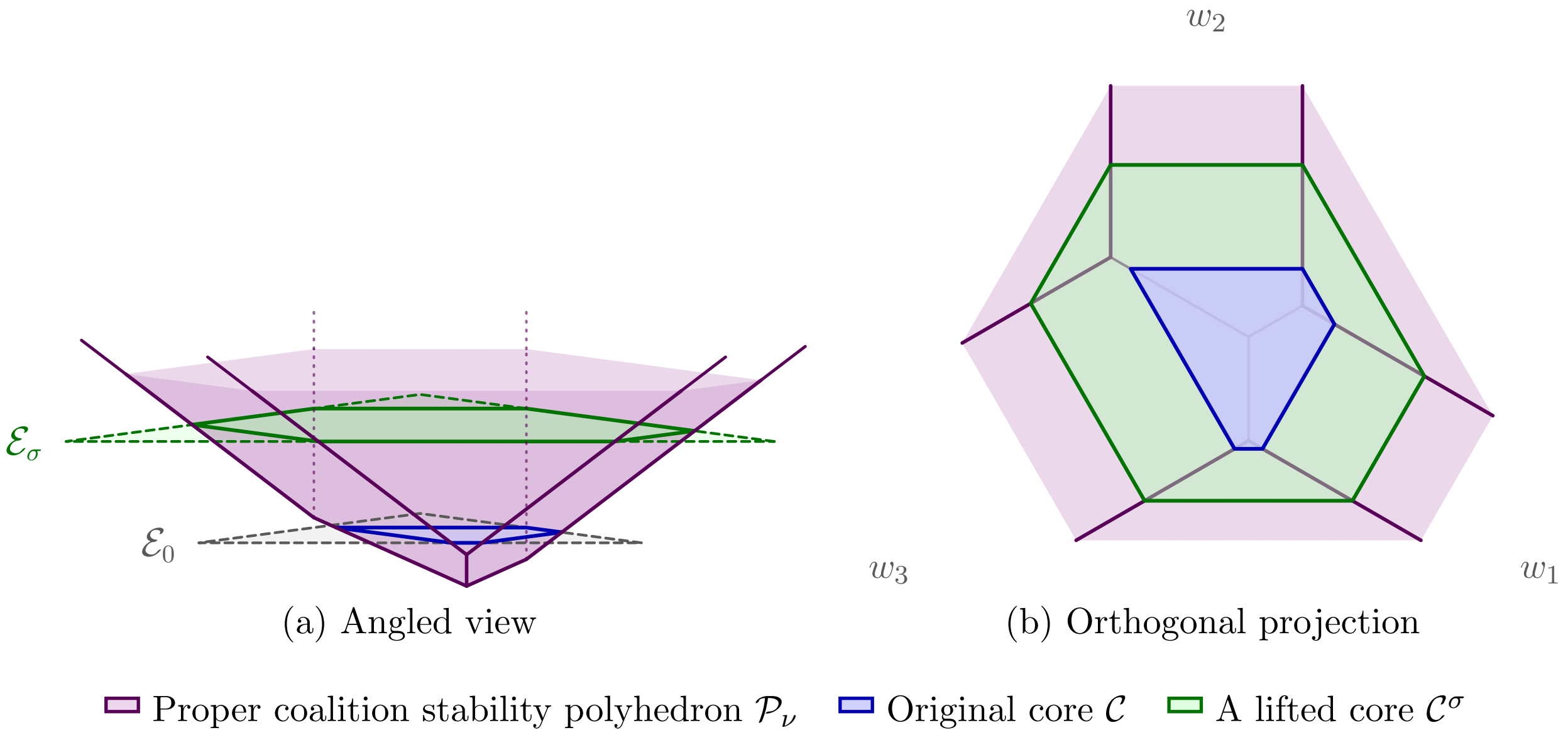
\begin{figure}[ht]
\centering
\begin{minipage}[b]{.52\textwidth}
\centering
\resizebox{\linewidth}{!}{%
\begin{tikzpicture}[
  x={(3.18cm,2.426cm)},
  y={(0cm,2.848cm)},
  z={(-3.18cm,2.426cm)},
  line join=round,
  line cap=round,
  poly face/.style={draw=none,fill=violet!45,fill opacity=.34},
  poly edge/.style={draw=violet!70!black,line width=1.27pt},
  hidden edge/.style={draw=violet!70!black,dash pattern=on .54pt off 2.65pt,
    draw opacity=.62,line width=.9pt},
  front recession/.style={draw=violet!70!black,line width=1.09pt},
  hidden recession/.style={draw=violet!70!black,dash pattern=on .54pt off 2.65pt,
    draw opacity=.62,line width=.9pt},
  plane/.style={draw=gray!70!black,fill=gray!35,fill opacity=.28,
    densely dashed,line width=.97pt},
  lifted plane/.style={draw=green!45!black,fill=green,fill opacity=.07,
    densely dashed,line width=.97pt},
  core/.style={draw=blue!70!black,fill=blue!22,fill opacity=.58,line width=1.33pt},
  lifted core/.style={draw=green!45!black,fill=green!32,fill opacity=.38,
    line width=1.33pt},
  small label/.style={font=\fontsize{13.3pt}{16pt}\selectfont,inner sep=1.5pt}
]

\begin{scope}[scale=.88]
  \coordinate (a) at (0,.57,.48);
  \coordinate (b) at (0,.57,1.33);
  \coordinate (c) at (0,1.42,.48);
  \coordinate (d) at (.57,0,.36);
  \coordinate (e) at (.57,0,1.33);
  \coordinate (f) at (1.54,0,.36);
  \coordinate (g) at (.48,.36,0);
  \coordinate (h) at (.48,1.42,0);
  \coordinate (i) at (1.54,.36,0);
  \coordinate (j) at (.345,.225,.135);

  \path[poly face] (a)--(b)--(c)--cycle;
  \path[poly face] (a)--(b)--(e)--(d)--(j)--cycle;
  \path[poly face] (a)--(c)--(h)--(g)--(j)--cycle;
  \path[poly face] (d)--(f)--(i)--(g)--(j)--cycle;
  \path[poly face] (d)--(e)--(f)--cycle;
  \path[poly face] (g)--(h)--(i)--cycle;

  \path[plane] (1,0,0)--(0,1,0)--(0,0,1)--cycle;
  \path[core]
    (.64,0,.36)--(.64,.36,0)--(.48,.52,0)--
    (.05,.52,.43)--(.57,0,.43)--cycle;

  \path[lifted plane] (1.6,0,0)--(0,1.6,0)--(0,0,1.6)--cycle;
  \path[lifted core]
    (0,1.12,.48)--(.48,1.12,0)--(1.24,.36,0)--
    (1.24,0,.36)--(.57,0,1.03)--(0,.57,1.03)--cycle;

  \draw[poly edge] (j)--(a) (j)--(d) (j)--(g);
  \draw[hidden edge] (a)--(c) (g)--(h);
  \draw[poly edge] (a)--(b) (d)--(e) (d)--(f) (g)--(i);

  \draw[front recession] (f)--++(.20,0,0);
  \draw[front recession] (i)--++(.20,0,0);
  \draw[hidden recession] (c)--++(0,.20,0);
  \draw[hidden recession] (h)--++(0,.20,0);
  \draw[front recession] (b)--++(0,0,.20);
  \draw[front recession] (e)--++(0,0,.20);

  \node[small label,text=gray!70!black,anchor=east] at (0,-.08,1.08)
    {$\mathcal E_0$};
  \node[small label,text=green!45!black,anchor=east] at (0,-.08,1.68)
    {$\mathcal E_\sigma$};
\end{scope}
\end{tikzpicture}
}
\smallskip
\textnormal{(a)} Angled view
\end{minipage}\hfill
\begin{minipage}[b]{.44\textwidth}
\centering
\resizebox{\linewidth}{!}{%
\begin{tikzpicture}[
  x=3cm,
  y=3cm,
  line join=round,
  line cap=round,
  poly face/.style={
    draw=none,
    fill=violet!45,
    fill opacity=.34
  },
  poly edge/.style={
    draw=violet!70!black,
    line width=1.08pt
  },
  internal edge/.style={
    draw=violet!70!black,
    line width=.78pt,
    opacity=.72
  },
  original core/.style={
    draw=blue!70!black,
    fill=blue!22,
    fill opacity=.82,
    line width=1.13pt
  },
  lifted core/.style={
    draw=green!45!black,
    fill=green!30,
    fill opacity=.42,
    line width=1.13pt
  },
  direction label/.style={
    font=\fontsize{11.3pt}{13.6pt}\selectfont,
    inner sep=1pt,
    text=gray!70!black
  }
]

\coordinate (a) at (-.339411,.269444);
\coordinate (d) at (.148492,-.379671);
\coordinate (g) at (.339411,.097980);
\coordinate (j) at (.148492,-.012247);

\coordinate (bcut) at (-.864741,-.033855);
\coordinate (ccut) at (-.339411,.876043);
\coordinate (ecut) at (-.461690,-.731960);
\coordinate (fcut) at (.758675,-.731960);
\coordinate (hcut) at (.339411,.876043);
\coordinate (icut) at (1.013233,-.291052);

\path[use as bounding box] (-1.20,-.90) rectangle (1.20,1.15);

\begin{scope}
  \path[poly face]
    (ccut) -- (hcut) -- (icut) --
    (fcut) -- (ecut) -- (bcut) -- cycle;

  \draw[internal edge] (j) -- (a) (j) -- (d) (j) -- (g);
  \draw[poly edge]
    (a) -- (bcut) (a) -- (ccut)
    (d) -- (ecut) (d) -- (fcut)
    (g) -- (hcut) (g) -- (icut);

  \path[lifted core]
    (-.622254,.106145) -- (-.339411,.596043) --
    (.339411,.596043) -- (.770746,-.151052) --
    (.516188,-.591960) -- (-.219203,-.591960) -- cycle;
  \path[original core]
    (-.268701,.228619) -- (.098995,-.408248) --
    (.197990,-.408248) -- (.452548,.032660) --
    (.339411,.228619) -- cycle;
\end{scope}

\node[direction label,anchor=south] at (0,1.055) {$w_2$};
\node[direction label,anchor=north west] at (1.095,-.795) {$w_1$};
\node[direction label,anchor=north east] at (-1.035,-.795) {$w_3$};

\end{tikzpicture}
}
\smallskip
\textnormal{(b)} Orthogonal projection
\end{minipage}
\medskip

\begingroup
\renewcommand{\arraystretch}{1.35}
\begin{tabular}{@{}lll@{}}
\tikz[baseline=-.6ex]{\path[draw=violet!70!black,fill=violet!16,line width=1pt] (0,0) rectangle (.34,.14);}
Proper coalition stability polyhedron $\mathcal P_\nu$
&
\tikz[baseline=-.6ex]{\path[draw=blue!70!black,fill=blue!18,line width=1pt] (0,0) rectangle (.34,.14);}
Original core $\mathcal C$
&
\tikz[baseline=-.6ex]{\path[draw=green!45!black,fill=green!12,line width=1pt] (0,0) rectangle (.34,.14);}
A lifted core $\mathcal C^\sigma$
\end{tabular}
\endgroup
\caption{An angled view and orthogonal projection of the proper coalition stability polyhedron and its core cross-sections.}
\label{fig:proper-coalition-polyhedron}
\end{figure}

In panel (a) of Figure \ref{fig:proper-coalition-polyhedron}, the proper coalition stability polyhedron is given together with its intersections with the original and the lifted efficiency hyperplanes; the intersection with $\mathcal E_0$ is the original core $\mathcal C$, and that with $\mathcal E_\sigma$ is the lifted core $\mathcal C^\sigma$. In panel (b), we show the orthogonal projection of the displayed portion of the proper coalition stability polyhedron onto an efficiency hyperplane, together with the two projected core cross-sections lying within it. Raising the total from $\nu(N)$ to $\nu(N)+\sigma$ slices the same polyhedron $\mathcal P_\nu$ at a higher level. The lifted core is therefore not an enlarged copy of the original core: it can reach parts of the boundary of $\mathcal P_\nu$ that the original core does not touch, so the coalitions that are indifferent between staying and leaving may differ from those in the original game. For $\sigma\ge0$, let $\Delta_\sigma:=\{\bm z\in\R_+^n:z(N)=\sigma\}$ denote the simplex of nonnegative subsidy vectors with total amount $\sigma$.

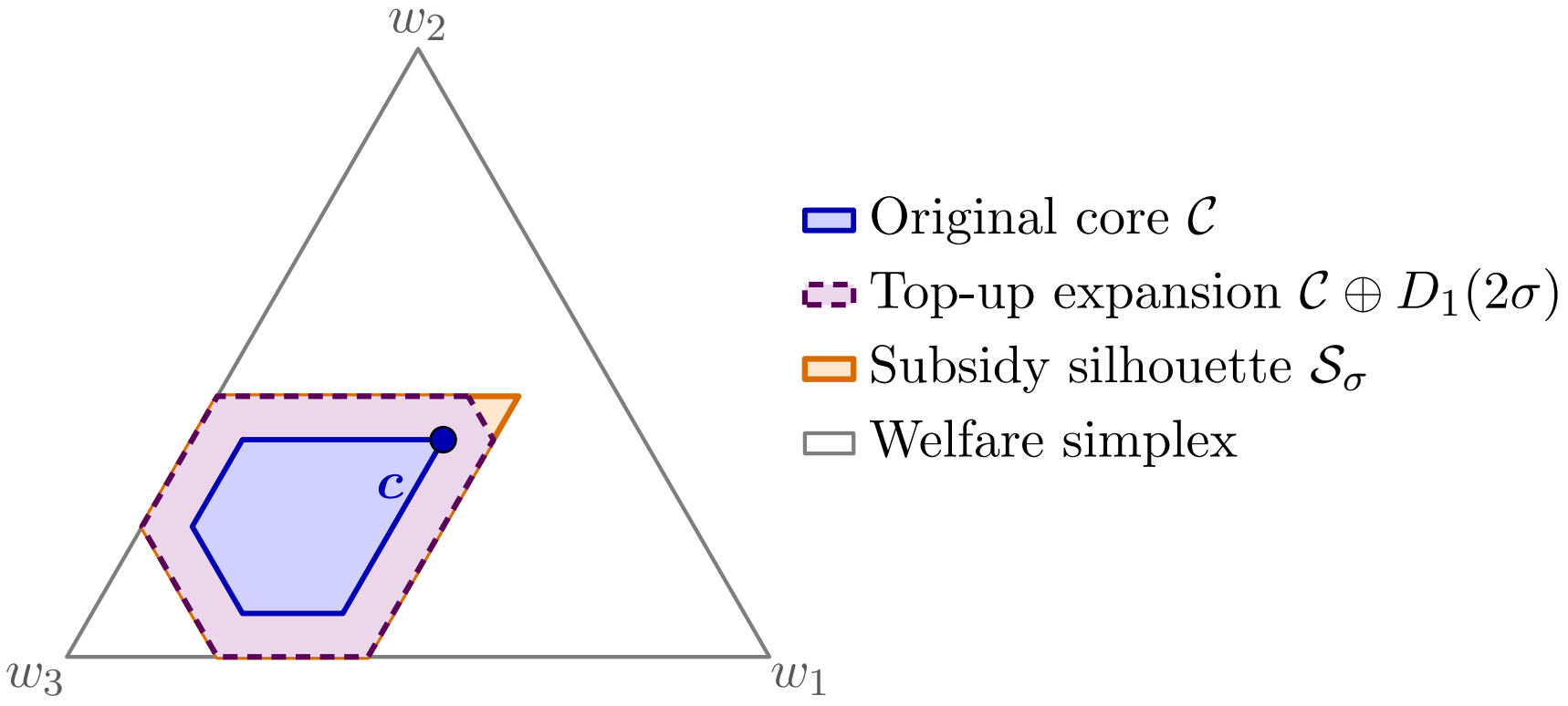
\begin{figure}[ht]
\centering
\begin{tikzpicture}[
  x=.49cm,
  y=.49cm,
  welfare simplex/.style={
    draw=gray!70!black,
    line width=.80pt,
    line join=round,
    opacity=.78
  },
  core/.style={
    draw=blue!70!black,
    fill=blue!18,
    line width=1.10pt,
    line join=round
  },
  expansion/.style={
    draw=violet!70!black,
    fill=violet!16,
    densely dashed,
    line width=1.15pt,
    line join=round
  },
  silhouette/.style={
    draw=orange!85!black,
    fill=orange!20,
    line width=1.20pt,
    line join=round
  },
  label/.style={font=\normalsize,inner sep=1pt}
]

\path[welfare simplex]
  (0,6) -- (5.1962,-3) -- (-5.1962,-3) -- cycle;

\node[label,anchor=south,text=gray!70!black] at (0,6.04) {$w_2$};
\node[label,anchor=north west,text=gray!70!black] at (5.12,-3.02) {$w_1$};
\node[label,anchor=north east,text=gray!70!black] at (-5.12,-3.02) {$w_3$};

\path[silhouette]
  (1.4846,.8571) -- (-2.9692,.8571) -- (-4.0827,-1.0714) --
  (-2.9692,-3) -- (-.7423,-3) -- cycle;

\path[expansion]
  (.7423,.8571) -- (-2.9692,.8571) -- (-4.0827,-1.0714) --
  (-2.9692,-3) -- (-.7423,-3) -- (1.1135,.2143) -- cycle;

\path[core]
  (.3712,.2143) -- (-2.5981,.2143) -- (-3.3404,-1.0714) --
  (-2.5981,-2.3571) -- (-1.1135,-2.3571) -- cycle;

\coordinate (c) at (.3712,.2143);
\filldraw[fill=blue!70!black,draw=black,line width=.5pt] (c) circle (2.6pt);
\node[label,anchor=north east,text=blue!70!black,xshift=-7pt,yshift=-6pt]
  at (c) {$\bm c$};

\begin{scope}[shift={(5.72,3.35)}]
  \path[core] (0,-.04) rectangle (.72,.26);
  \node[label,anchor=west] at (.86,.11) {Original core $\mathcal C$};

  \path[expansion] (0,-1.14) rectangle (.72,-.84);
  \node[label,anchor=west] at (.86,-.99)
    {Top-up expansion $\mathcal C\oplus D_1(2\sigma)$};

  \path[silhouette] (0,-2.24) rectangle (.72,-1.94);
  \node[label,anchor=west] at (.86,-2.09)
    {Subsidy silhouette $\mathcal S_\sigma$};

  \path[welfare simplex] (0,-3.34) rectangle (.72,-3.04);
  \node[label,anchor=west] at (.86,-3.19) {Welfare simplex};
\end{scope}

\end{tikzpicture}
\caption{The top-up expansion and the subsidy silhouette within the three-member welfare simplex.}
\label{fig:three-player-subsidy-bulge}
\end{figure}

For a subsidy budget $\sigma\ge0$, we collect the subsidy vectors which are nonnegative and cost at most $\sigma$ in the subsidy budget set
\begin{equation}\label{eq:subsidysimplex}
Z_\sigma
:=
\{\bm z\in\R_+^n:z(N)\le\sigma\}.
\end{equation}
 Since $\bm z\ge\bm0$, we have $z(N)=\lVert\bm z\rVert_1$, so the subsidy budget limits the total of the sponsor's nonnegative payments. As in Section~\ref{sec:deviations}, the second instrument, a deviation from the target, uses no external resources and belongs to $D_q(\delta)$ for $q\in\{1,\infty\}$ and $\delta\ge0$, just as $Z_\sigma$ is the set of admissible subsidy vectors. The prescribed target welfare allocations are located on the baseline efficiency hyperplane, so any comparison with a target must be made on that plane. Hence, under a contract in which the sponsor pays only as long as the grand coalition remains in existence, we project the post-subsidy welfare vectors achievable with budget $\sigma$ onto the baseline efficiency hyperplane along feasible subsidy directions. By tracing the lifted core backward along these directions, we can determine which baseline welfare allocations become implementable with an external subsidy. We refer to this projection as the subsidy silhouette: 
\begin{equation}\label{eq:subsidysilhouette}
\mathcal S_\sigma
:=
\left\{
\bm w\in\mathcal E_0:
\exists\,\bm z\in Z_\sigma
\text{ such that }
\bm w+\bm z\in\mathcal P_\nu
\right\}.
\end{equation}
 The vector $\bm w$ is the welfare allocation prior to the application of the subsidy and may violate the coalition constraints; yet, membership in $\mathcal S_\sigma$ means that there is a nonnegative contingent payment, the total amount of which does not exceed $\sigma$, that renders the post-subsidy welfare vector stable. The subsidy silhouette has this form because each payment to a member counts in every coalition constraint that contains this member. If we expanded the core by a norm ball, we would ignore this overlap. In Proposition~\ref{prop:symmetriccomparison}, we show that the subsidy silhouette contains such an expansion, and in Figure~\ref{fig:three-player-subsidy-bulge}, we show that it can be strictly larger. In Proposition~\ref{prop:subsidysilhouette}, we link the subsidy silhouette to the lifted core and describe how the silhouette changes with the subsidy budget. In its statement, $-L:=\{-\bm\ell:\bm\ell\in L\}$ denotes the reflection of a set $L\subseteq\R^n$ through the origin.

\begin{proposition}\label{prop:subsidysilhouette}
For every $\sigma\ge0$, the subsidy silhouette has the representations 
\begin{align}
\mathcal S_\sigma
&=
\operatorname{proj}_{\bm w}
\left\{
(\bm w,\bm z):
\bm w\in\mathcal E_0,\ 
\bm z\ge\bm0,\ 
z(N)\le\sigma,\ 
\bm w+\bm z\in\mathcal P_\nu
\right\},\label{eq:silhouetteprojection}\\
&=
\mathcal E_0\cap
\left(\mathcal P_\nu\oplus(-Z_\sigma)\right),\label{eq:silhouetteminkowski}\\
&=
\mathcal C^\sigma\oplus(-\Delta_\sigma).\label{eq:silhouettelifted}
\end{align}
 It follows that $\mathcal S_0=\mathcal C$. Each $\mathcal S_\sigma$ is a nonempty compact convex polytope, and $\mathcal S_{\sigma_1}\subseteq\mathcal S_{\sigma_2}$ whenever $0\le\sigma_1\le\sigma_2$.
\end{proposition}

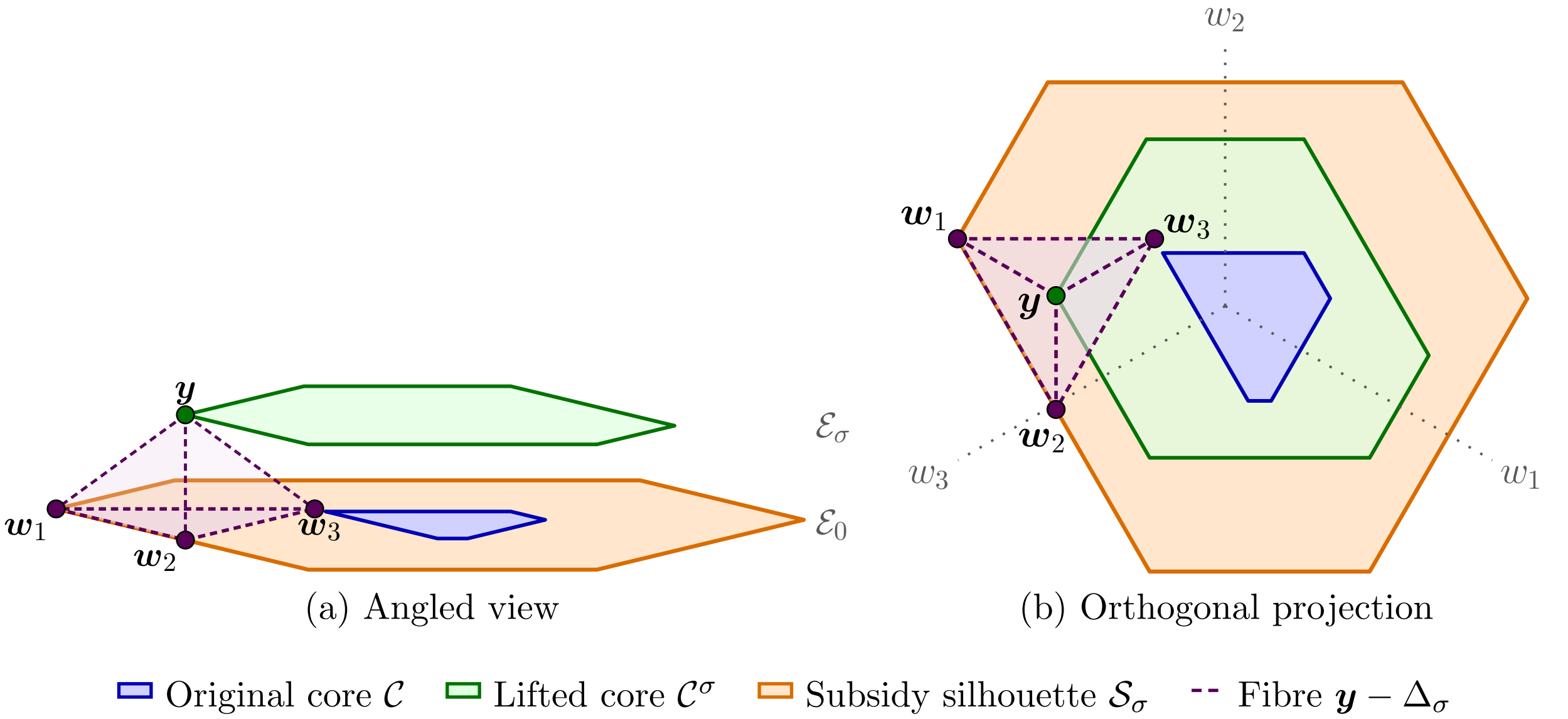
\begin{figure}[ht]
\centering
\begin{minipage}[b]{.55\textwidth}
\centering
\resizebox{\linewidth}{!}{%
\begin{tikzpicture}[
  plane/.style={draw=gray!70!black,line width=1.09pt,line join=round,opacity=.78},
  lifted plane/.style={
    draw=green!45!black,
    fill=green!12,
    fill opacity=.08,
    densely dashed,
    line width=1.09pt,
    line join=round
  },
  original core/.style={
    draw=blue!70!black,
    fill=blue!18,
    line width=1.5pt,
    line join=round
  },
  attainable/.style={
    draw=orange!85!black,
    fill=orange!20,
    line width=1.64pt,
    line join=round
  },
  subsidized core/.style={
    draw=green!45!black,
    fill=green!12,
    fill opacity=.72,
    line width=1.5pt,
    line join=round
  },
  lift edge/.style={
    draw=violet!70!black,
    densely dashed,
    line width=1.23pt
  },
  hidden edge/.style={
    draw=violet!70!black,
    densely dashed,
    line width=1.23pt
  },
  base edge/.style={
    draw=violet!70!black,
    densely dashed,
    line width=1.43pt,
    line join=round
  },
  point label/.style={
    font=\fontsize{15pt}{18pt}\selectfont,
    inner sep=1pt,
    text=black
  },
  legend label/.style={
  font=\fontsize{6.25pt}{7.5pt}\selectfont,
    anchor=west,
    inner sep=0pt
  },
  plane label/.style={
    font=\fontsize{15pt}{18pt}\selectfont,
    inner sep=1pt,
    text=gray!70!black
  }
]


\begin{scope}[cm={4.4,0,0,.612,(5.0cm,1.30cm)}]
  \path[plane]
    (-.707107,-.408248) -- (.707107,-.408248) --
    (0,.816497) -- cycle;
\end{scope}
\node[plane label,anchor=west] at (10.85,2.65) {$\mathcal E_\sigma$};
\node[plane label,anchor=west] at (10.85,1.25) {$\mathcal E_0$};

\begin{scope}[cm={4.4,0,0,.612,(5.0cm,1.30cm)}]
  \path[attainable]
    (-1.152584,.289856) -- (-.325269,-1.143095) --
    (.622254,-1.143095) -- (1.301076,.032660) --
    (.763675,.963466) -- (-.763675,.963466) -- cycle;
  \path[original core]
    (-.268701,.228619) -- (.098995,-.408248) --
    (.197990,-.408248) -- (.452548,.032660) --
    (.339411,.228619) -- cycle;

  \coordinate (xone) at (-1.152584,.289856);
  \coordinate (xtwo) at (-.728320,-.444991);
  \coordinate (xthree) at (-.304056,.289856);
\end{scope}

\begin{scope}[cm={4.4,0,0,.612,(5.0cm,2.809cm)}]
  \path[subsidized core]
    (-.728320,.044907) -- (-.325269,-.653197) --
    (.622254,-.653197) -- (.876812,-.212289) --
    (.339411,.718517) -- (-.339411,.718517) -- cycle;
  \coordinate (ypoint) at (-.728320,.044907);
\end{scope}

\path[fill=violet!16,fill opacity=.55,draw=none]
  (xone) -- (xtwo) -- (xthree) -- cycle;
\path[fill=violet!16,fill opacity=.28,draw=none]
  (ypoint) -- (xone) -- (xtwo) -- cycle;
\path[fill=violet!16,fill opacity=.20,draw=none]
  (ypoint) -- (xtwo) -- (xthree) -- cycle;

\draw[base edge] (xone) -- (xtwo) -- (xthree) -- cycle;
\draw[lift edge] (ypoint) -- (xone);
\draw[lift edge] (ypoint) -- (xtwo);
\draw[hidden edge] (ypoint) -- (xthree);

\filldraw[fill=violet!70!black,draw=black,line width=.68pt]
  (xone) circle (3.55pt);
\filldraw[fill=violet!70!black,draw=black,line width=.68pt]
  (xtwo) circle (3.55pt);
\filldraw[fill=violet!70!black,draw=black,line width=.68pt]
  (xthree) circle (3.55pt);
\filldraw[fill=green!45!black,draw=black,line width=.68pt]
  (ypoint) circle (3.55pt);

\node[point label,anchor=north east,xshift=-2pt,yshift=-3pt]
  at (xone) {$\bm w_1$};
\node[point label,anchor=north east,xshift=-2pt,yshift=-3pt]
  at (xtwo) {$\bm w_2$};
\node[point label,anchor=north,xshift=2pt,yshift=-3pt]
  at (xthree) {$\bm w_3$};
\node[point label,anchor=south,yshift=3pt]
  at (ypoint) {$\bm y$};

\end{tikzpicture}
}
\smallskip
\textnormal{(a)} Angled view
\end{minipage}\hfill
\begin{minipage}[b]{.42\textwidth}
\centering
\resizebox{\linewidth}{!}{%
\begin{tikzpicture}[
  x=3cm,
  y=3cm,
  welfare direction/.style={
    draw=gray!70!black,
    loosely dotted,
    line width=.92pt
  },
  original core/.style={
    draw=blue!70!black,
    fill=blue!18,
    line width=1.36pt,
    line join=round
  },
  projected core/.style={
    draw=green!45!black,
    fill=green!12,
    fill opacity=.72,
    line width=1.36pt,
    line join=round
  },
  attainable/.style={
    draw=orange!85!black,
    fill=orange!20,
    line width=1.48pt,
    line join=round
  },
  fiber edge/.style={
    draw=violet!70!black,
    densely dashed,
    line width=1.29pt,
    line join=round
  },
  radius/.style={
    draw=violet!70!black,
    densely dashed,
    line width=1.29pt
  },
  point label/.style={
    font=\fontsize{13.6pt}{16.3pt}\selectfont,
    inner sep=1pt,
    text=black
  },
  direction label/.style={
    font=\fontsize{13.6pt}{16.3pt}\selectfont,
    inner sep=1pt,
    text=gray!70!black
  },
  legend label/.style={font=\scriptsize,anchor=west,inner sep=0pt}
]


\path[attainable]
  (-1.152584,.289856) -- (-.325269,-1.143095) --
  (.622254,-1.143095) -- (1.301076,.032660) --
  (.763675,.963466) -- (-.763675,.963466) -- cycle;

\path[projected core]
  (-.728320,.044907) -- (-.325269,-.653197) --
  (.622254,-.653197) -- (.876812,-.212289) --
  (.339411,.718517) -- (-.339411,.718517) -- cycle;

\path[original core]
  (-.268701,.228619) -- (.098995,-.408248) --
  (.197990,-.408248) -- (.452548,.032660) --
  (.339411,.228619) -- cycle;

\draw[welfare direction] (0,0) -- (0,1.15);
\draw[welfare direction] (0,0) -- (1.15,-.664);
\draw[welfare direction] (0,0) -- (-1.15,-.664);

\node[direction label,anchor=south] at (0,1.17) {$w_2$};
\node[direction label,anchor=north west] at (1.17,-.675) {$w_1$};
\node[direction label,anchor=north east] at (-1.17,-.675) {$w_3$};

\coordinate (xone) at (-1.152584,.289856);
\coordinate (xtwo) at (-.728320,-.444991);
\coordinate (xthree) at (-.304056,.289856);
\coordinate (ypoint) at (-.728320,.044907);

\path[fill=violet!16,fill opacity=.55,draw=none]
  (xone) -- (xtwo) -- (xthree) -- cycle;
\draw[fiber edge] (xone) -- (xtwo) -- (xthree) -- cycle;
\draw[radius] (ypoint) -- (xone);
\draw[radius] (ypoint) -- (xtwo);
\draw[radius] (ypoint) -- (xthree);

\filldraw[fill=violet!70!black,draw=black,line width=.62pt]
  (xone) circle (3.2pt);
\filldraw[fill=violet!70!black,draw=black,line width=.62pt]
  (xtwo) circle (3.2pt);
\filldraw[fill=violet!70!black,draw=black,line width=.62pt]
  (xthree) circle (3.2pt);
\filldraw[fill=green!45!black,draw=black,line width=.62pt]
  (ypoint) circle (3.2pt);

\node[point label,anchor=south east,xshift=-2pt,yshift=2pt]
  at (xone) {$\bm w_1$};
\node[point label,anchor=north east,xshift=5pt,yshift=-6pt]
  at (xtwo) {$\bm w_2$};
\node[point label,anchor=north,xshift=12pt,yshift=10pt]
  at (xthree) {$\bm w_3$};
\node[point label,anchor=east,xshift=-4pt,yshift=-4pt]
  at (ypoint) {$\bm y$};

\end{tikzpicture}
}
\smallskip
\textnormal{(b)} Orthogonal projection
\end{minipage}
\medskip

\begingroup
\renewcommand{\arraystretch}{1.35}
\begin{tabular}{@{}llll@{}}
\tikz[baseline=-.6ex]{\path[draw=blue!70!black,fill=blue!18,line width=1pt] (0,0) rectangle (.34,.14);}
Original core $\mathcal C$
&
\tikz[baseline=-.6ex]{\path[draw=green!45!black,fill=green!12,line width=1pt] (0,0) rectangle (.34,.14);}
Lifted core $\mathcal C^\sigma$
&
\tikz[baseline=-.6ex]{\path[draw=orange!85!black,fill=orange!20,line width=1pt] (0,0) rectangle (.34,.14);}
Subsidy silhouette $\mathcal S_\sigma$
&
\tikz[baseline=-.6ex]{\draw[violet!70!black,densely dashed,line width=1pt] (0,.07) -- (.34,.07);}
Fibre $\bm y-\Delta_\sigma$
\end{tabular}
\endgroup
\caption{A subsidy fibre and its projection onto the baseline efficiency hyperplane.}
\label{fig:subsidy-projection-simplex}
\end{figure}

In the representation \eqref{eq:silhouettelifted}, subtracting the full simplex $\Delta_\sigma$ from $\mathcal C^\sigma$ suffices because spending any remaining budget only relaxes coalition constraints. For each $\bm y\in\mathcal C^\sigma$, the pre-subsidy allocations from which the sponsor can reach $\bm y$ form the fibre $\bm y-\Delta_\sigma$, whose vertices $\bm w_i=\bm y-\sigma\bm e_i$ (with $\bm e_i$ the $i$-th standard basis vector) assign the entire budget to member $i$. In Figure~\ref{fig:subsidy-projection-simplex}, we show one fibre for $n=3$ and its orthogonal projection onto $\mathcal E_0$. The union of these fibres over $\bm y\in\mathcal C^\sigma$ is the orange subsidy silhouette $\mathcal S_\sigma$.

The sponsor can also pay after the members reach an agreement. The members first agree on a core allocation $\bm c\in\mathcal C$, and the pre-subsidy welfare allocation is $\bm w=\bm c+\bm d$ for a zero-sum side payment $\bm d$. Writing $\bm d=\bm d^+-\bm d^-$ as in Section~\ref{sec:deviations}, the sponsor must pay $\bm d^-$, which compensates every member who loses relative to $\bm c$. Because $d(N)=0$, this payment costs $d^-(N)=\frac12\lVert\bm d\rVert_1$. We call this regime, with $\bm c$ chosen as the core allocation closest to $\bm w$, the top-up regime. Under the commitment regime, where the sponsor commits before the members renegotiate, the sponsor needs to repair only the coalition constraints that $\bm w$ violates, and one payment can repair several of them at once. In Proposition~\ref{prop:symmetriccomparison}, we compare the two regimes under the $\ell^1$ and $\ell^\infty$ norms.

\begin{proposition}\label{prop:symmetriccomparison}
For each $\sigma\ge0$, 
$$\mathcal C\oplus D_1(2\sigma) \subseteq\mathcal S_\sigma, \qquad \mathcal C\oplus D_\infty\left(\frac{\sigma}{\lfloor n/2\rfloor}\right) \subseteq\mathcal S_\sigma.$$

\end{proposition}

By Proposition~\ref{prop:symmetriccomparison}, the commitment regime reaches every welfare allocation in the top-up expansion $\mathcal C\oplus D_1(2\sigma)$ and possibly more. Under the top-up regime, the final welfare vector $\bm c+\bm d^+$ keeps the initial core allocation $\bm c$ as a floor, whereas under the commitment regime members may renegotiate to any allocation in $\mathcal C^\sigma$, including faces of $\mathcal P_\nu$ that $\mathcal E_0$ does not meet. In both regimes, each dollar adds one dollar of total welfare, so any saving comes solely from renegotiation. In Figure~\ref{fig:three-player-subsidy-bulge}, we illustrate this strict inclusion for $n=3$, where $\lVert\bm d\rVert_1=2\lVert\bm d\rVert_\infty$ so $\mathcal C\oplus D_1(2\sigma)=\mathcal C\oplus D_\infty(\sigma)$: the purple top-up expansion is strictly contained in the orange subsidy silhouette $\mathcal S_\sigma$.

At the core allocation $\bm c$ in Figure~\ref{fig:three-player-subsidy-bulge}, the constraints for $\{1,3\}$ and $\{2,3\}$ both bind. If a zero-sum deviation lowers member~3's welfare by $\delta$ and raises members~1 and~2 by $\delta/2$ each, both pairs fall short of their outside values by $\delta/2$. Under the top-up regime, the sponsor must pay $\delta$ to restore member~3 to $\bm c$, whereas under the commitment regime a single payment of $\delta/2$ to member~3 satisfies both pair constraints at once. With the same budget, the sponsor thus reaches twice as far from the core in this direction. In any three-member game, the self-financing allocation where $\{i,j\}$ and $\{i,k\}$ bind gives member~$i$ welfare $\nu(\{i,j\})+\nu(\{i,k\})-\nu(N)$. Whenever this quantity is positive, the allocation lies in $\mathcal C$ and the commitment regime costs strictly less than the top-up regime for some pre-subsidy allocations.

\subsection{Minimum subsidy \texorpdfstring{to implement the target}{to implement the target}}\label{sec:minimumsubsidy}

\begin{figure}[ht]
\centering
\begin{tikzpicture}[
  x=1.9cm,
  y=1.9cm,
  original core/.style={
    draw=blue!70!black,
    fill=blue!18,
    line width=1.10pt,
    line join=round
  },
  subsidy silhouette/.style={
    draw=orange!85!black,
    fill=orange!20,
    line width=1.20pt,
    line join=round
  },
  welfare simplex/.style={
    draw=gray!70!black,
    line width=.80pt,
    line join=round,
    opacity=.78
  },
  direction label/.style={
    font=\normalsize,
    inner sep=1pt,
    text=gray!70!black
  },
  legend label/.style={
    font=\normalsize,
    anchor=west,
    inner sep=0pt
  }
]

\path[subsidy silhouette]
  (-.884499,-.952285) -- (.884499,-.952285) --
  (1.415445,-.032660) -- (.679438,1.242141) --
  (-.509732,1.242141) -- (-1.330592,-.179629) -- cycle;

\path[welfare simplex]
  (-.707107,.408248) -- (.707107,.408248) --
  (0,-.816497) -- cycle;
\node[direction label,anchor=south east,xshift=-2pt,yshift=2pt]
  at (-.55,.408248) {$w_2$};
\node[direction label,anchor=south west,xshift=2pt,yshift=2pt]
  at (.55,.408248) {$w_1$};
\node[direction label,anchor=north,yshift=-2pt]
  at (0.25,-.72) {$w_3$};

\path[original core]
  (-.332340,-.118392) -- (.403051,-.118392) --
  (.452548,-.032660) -- (.197990,.408248) --
  (-.028284,.408248) -- cycle;

\filldraw[fill=red!75!black,draw=black,line width=.5pt]
  (-.898573,-.927909) circle (2.6pt);

\begin{scope}[shift={(1.70,.30)}]
  \path[original core] (0,.363) rectangle (.179,.437);
  \node[legend label] at (.29,.40) {Original core $\mathcal C$};

  \path[subsidy silhouette] (0,-.037) rectangle (.179,.037);
  \node[legend label] at (.29,0) {Subsidy silhouette $\mathcal S_{\sigma^\star}$};

  \filldraw[fill=red!75!black,draw=black,line width=.5pt]
    (.09,-.40) circle (2.6pt);
  \node[legend label] at (.29,-.40) {Target $\bar{\bm w}$};
\end{scope}

\end{tikzpicture}
\caption{Target implementation at the minimum subsidy $\sigma^\star$.}
\label{fig:exact-target-reach}
\end{figure}
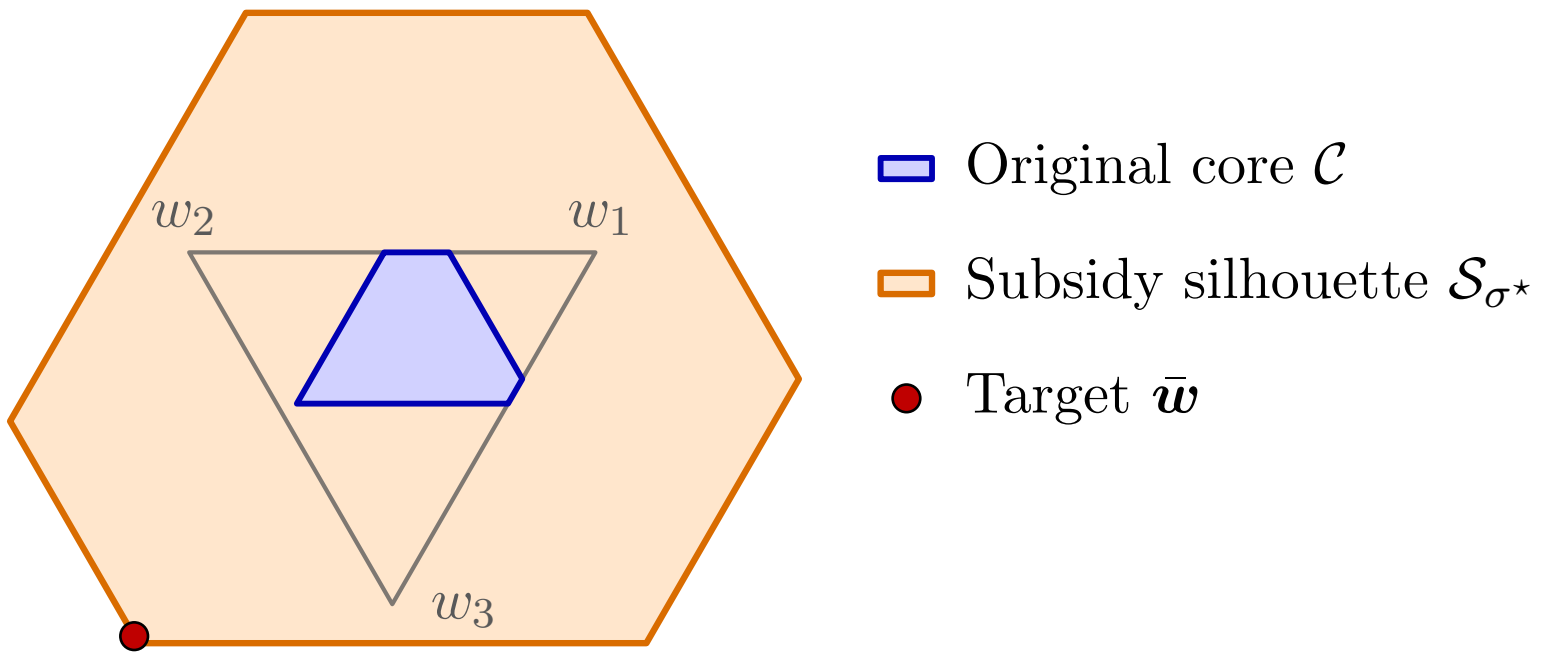

Implementing $\bar{\bm w}\in\mathcal E_0$ with no deviation requires $\bar{\bm w}\in\mathcal S_\sigma$. Because the silhouettes $\mathcal S_\sigma$ are nested, we define for any pre-subsidy welfare allocation $\bm w$$\in\mathcal E_0$ the function $s_\nu:\mathcal E_0\to\R_+$ by
\begin{equation}\label{eq:minimumsubsidy}
s_\nu(\bm w)
:=
\min
\left\{
z(N):
\bm z\ge\bm0,\ 
\bm w+\bm z\in\mathcal P_\nu
\right\}.
\end{equation}
\citet{meir2011} and \citet[Section~5]{bachrach2018} call $s_\nu(\bm w)$ the cost of stability of $\bm w$. The minimum subsidy needed to implement the target is therefore
$$\sigma^\star:=s_\nu(\bar{\bm w})=\min\{\sigma\ge0:\bar{\bm w}\in\mathcal S_\sigma\}.$$
In Figure \ref{fig:exact-target-reach}, we illustrate how the subsidy silhouette expands until it contains $\bar{\bm w}$ at $\sigma^\star$.

By writing out the proper coalition constraints explicitly, we obtain the linear program 
\begin{equation}\label{eq:minimumsubsidylp}
\begin{aligned}
s_\nu(\bm w)
=
\min_{\bm z}\quad
&\sum_{i\in N}z_i\\
\text{subject to}\quad
&z(A)\ge\nu(A)-w(A),
&&A\subsetneq N,\\
&z_i\ge0,
&&i\in N.
\end{aligned}
\end{equation}
 The subsidy silhouette $\mathcal S_\sigma$ is the $\sigma$-sublevel set of $s_\nu$. Because the cost of stability of $(N,\nu)$ is zero, the extended core of \citet{bejangomez2009} and \citet[Section~5]{bachrach2018} is the sublevel set $\mathcal S_0=\mathcal C$.

The target's $\ell^1$ distance from the core is
$$\operatorname{dist}_1(\bar{\bm w},\mathcal C) := \min_{\bm c\in\mathcal C} \lVert\bar{\bm w}-\bm c\rVert_1,$$
 the smallest total absolute difference between the target welfare allocation and a core allocation. The set $\mathcal S_\sigma$ first contains the target at the budget $\sigma^\star$, and the top-up expansion $\mathcal C\oplus D_1(2\sigma)$ first contains it at the budget $\frac12\operatorname{dist}_1(\bar{\bm w},\mathcal C)$. As stated in Proposition \ref{prop:symmetriccomparison}, the first budget is less than or equal to the second, so the subsidy needed under the commitment regime is at most the subsidy needed under the top-up regime. In Figure \ref{fig:three-player-subsidy-bulge}, we give an example where the saving is strict. When we substitute $\bm w=\bar{\bm w}$ into \eqref{eq:minimumsubsidylp}, each right-hand side becomes the target implementation gap $g_A$ from Definition \ref{def:gap}, and the optimal value of \eqref{eq:minimumsubsidylp} is the budget $\sigma^\star$ needed to implement the target. In the dual of the linear program \eqref{eq:minimumsubsidylp}, each coalition's participation gap receives a nonnegative weight. Under the member load restrictions defined below, each feasible weighting gives a lower bound on the required subsidy, and the largest of these lower bounds equals the minimum budget. Let $\bm\lambda=(\lambda_A)_{\emptyset\ne A\subsetneq N}\in\R_+^{2^n-2}$ denote the weight given to each nonempty proper coalition. Any payment to member $i$ counts in every coalition constraint that contains $i$, so we define the load of member $i\in N$ as
$$r_i(\bm\lambda) := \sum_{\substack{A\subsetneq N\\i\in A}}\lambda_A.$$
 We collect the loads into the vector $\bm r(\bm\lambda):=(r_i(\bm\lambda))_{i\in N}$. For any nonnegative weighting having the property that $r_i(\bm\lambda)\le1$ for each member, the weighted sum of the coalition gaps, $\sum_{A\subsetneq N}\lambda_A(\nu(A)-w(A))$, is a lower bound for the subsidy $s_\nu(\bm w)$, and under the optimal weighting, this bound holds with equality. The load $r_i(\bm\lambda)$ is the reduction in the weighted gap per dollar paid to member $i$. In Proposition \ref{prop:minimumsubsidy}, we give the dual representation of $s_\nu$ in terms of these weights.

\begin{proposition}\label{prop:minimumsubsidy}
The function $s_\nu$ is finite, nonnegative, convex, and piecewise linear on $\mathcal E_0$, with dual representation 
\begin{equation}\label{eq:minimumsubsidydual}
s_\nu(\bm w)
=
\max_{\substack{\bm\lambda\ge\bm0\\r_i(\bm\lambda)\le1\ \forall i\in N}}
\sum_{A\subsetneq N}
\lambda_A\left(\nu(A)-w(A)\right).
\end{equation}

\end{proposition}

At an optimum, a positive weight $\lambda_A$ means that the participation constraint of coalition $A$ binds, so its gap helps determine the required budget. If every member load equals one, the weights form a balanced family, and the weighted gap equals $\sum_{A\subsetneq N}\lambda_A\nu(A)-\nu(N)$ for every $\bm w\in\mathcal E_0$. The largest value of this expression over balanced families is the cost of stability of a game with an empty core \citep[Equation~(1)]{meir2011}. Our game is balanced, so this value is at most zero. Every weighting that certifies a positive subsidy therefore has some member load below one.

\subsection{The implementation frontier}\label{sec:implementationfrontier}

When the sponsor's budget $\sigma$ falls below $\sigma^\star$, we have $\bar{\bm w}\notin\mathcal S_\sigma$, so maintaining participation requires a deviation from the target. As shown in Section~\ref{sec:targets}, a one-dollar change in a member's premium shifts its welfare by one dollar, so a deviation tolerance $\delta\ge0$ on target premiums corresponds to the target neighbourhood $B_q(\bar{\bm w},\delta)=\{\bar{\bm w}\}\oplus D_q(\delta)$ from Section~\ref{sec:deviations} for $q\in\{1,\infty\}$. For $q\in\{1,\infty\}$, let $\Phi_q:\R_+\to\R_+$ map each subsidy budget to the smallest tolerance at which the target neighbourhood intersects the subsidy silhouette:
\begin{equation}\label{eq:frontierintersection}
\Phi_q(\sigma) := \inf \left\{\delta\ge0:B_q(\bar{\bm w},\delta)\cap\mathcal S_\sigma\ne\emptyset\right\}.
\end{equation}
We call $\Phi_q$ the implementation frontier of $\bar{\bm w}$. At $\sigma=0$, we have $\mathcal S_0=\mathcal C$, so by Lemma~\ref{lem:minkowski} the condition $B_q(\bar{\bm w},\delta)\cap\mathcal C\ne\emptyset$ is equivalent to $\bar{\bm w}\in\mathcal C\oplus D_q(\delta)$.

We denote the welfare allocation before the subsidy as $\bar{\bm w}+\bm d$ and the welfare vector after the subsidy as $\bar{\bm w}+\bm d+\bm z$. The coalition constraints then take the form $d(A)+z(A)\ge g_A$, and the implementation frontier has the linear-programming formulation
\begin{equation}\label{eq:frontier}
\begin{aligned}
\Phi_q(\sigma) =\min_{\delta,\bm d,\bm z}\quad
&\delta\\
\text{subject to}\quad
&d(A)+z(A)\ge g_A,\quad A\subsetneq N,\\
&d(N)=0,\quad \lVert\bm d\rVert_q\le\delta,\quad \bm z\ge\bm0,\quad z(N)\le\sigma,\quad \delta\ge0.
\end{aligned}
\end{equation}
 For both norms, the constraint $\lVert\bm d\rVert_q\le\delta$ can be written as finitely many linear inequalities, so \eqref{eq:frontier} is a linear program.

In Theorem~\ref{thm:frontier}, we show that the implementation frontier equals the value of the linear program \eqref{eq:frontier} and the distance from the target to the subsidy silhouette, and we describe how it changes with the subsidy budget.

\begin{theorem}\label{thm:frontier}
Assume that $(N, \nu)$ is balanced and zero-normalized, and let $\bar{\bm w}$ be an element of $\mathcal E_0$. For $q\in\{1,\infty\}$ and every $\sigma\ge0$, the implementation frontier \eqref{eq:frontierintersection} equals the value of the linear program \eqref{eq:frontier}, and
\begin{align}
\Phi_q(\sigma) &= \operatorname{dist}_q\left(\bar{\bm w},\mathcal S_\sigma\right),\label{eq:frontierdistance}\\
&= \inf\left\{\delta\ge0:\mathcal C^\sigma\cap\left(\{\bar{\bm w}\}\oplus D_q(\delta)\oplus\Delta_\sigma\right)\ne\emptyset\right\}.\label{eq:frontierlifted}
\end{align}
 The function $\Phi_q$ is nonnegative, nonincreasing, convex, continuous, and piecewise linear, with $\Phi_q(0)=\operatorname{dist}_q(\bar{\bm w},\mathcal C)$. Moreover, $\Phi_q(\sigma)=0$ if and only if $\sigma\ge\sigma^\star$.
\end{theorem}

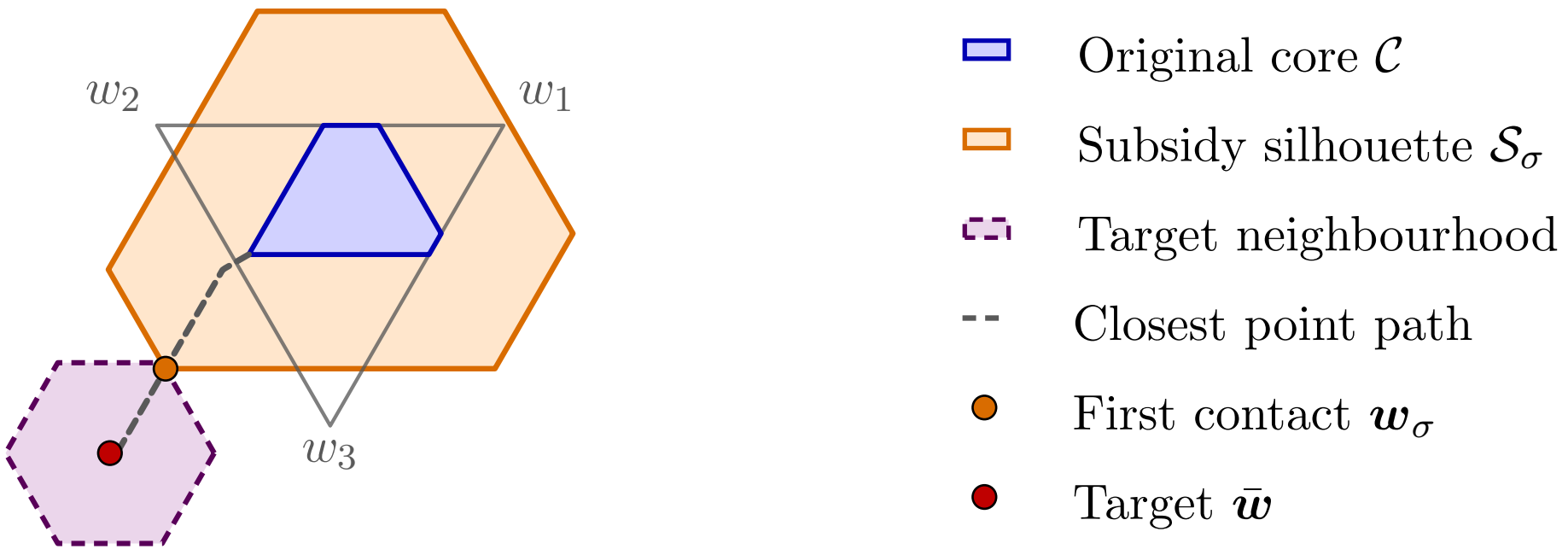
\begin{figure}[ht]
\centering
\begin{minipage}[c]{.57\textwidth}
\centering
\begin{tikzpicture}[
  x=1.9cm,
  y=1.9cm,
  original core/.style={
    draw=blue!70!black,
    fill=blue!18,
    line width=1.10pt,
    line join=round
  },
  subsidy silhouette/.style={
    draw=orange!85!black,
    fill=orange!20,
    line width=1.20pt,
    line join=round
  },
  target neighborhood/.style={
    draw=violet!70!black,
    fill=violet!16,
    densely dashed,
    line width=1.15pt,
    line join=round
  },
  welfare simplex/.style={
    draw=gray!70!black,
    line width=.80pt,
    line join=round,
    opacity=.78
  },
  policy path/.style={
    draw=gray!70!black,
    densely dashed,
    line width=1.35pt,
    line cap=round,
    line join=round
  },
  direction label/.style={
    font=\normalsize,
    inner sep=1pt,
    text=gray!70!black
  }
]

\path[subsidy silhouette]
  (-.671751,-.583795) -- (.671751,-.583795) --
  (.989949,-.032660) -- (.466690,.873651) --
  (-.296985,.873651) -- (-.905097,-.179629) -- cycle;

\path[welfare simplex]
  (-.707107,.408248) -- (.707107,.408248) --
  (0,-.816497) -- cycle;
\node[direction label,anchor=south east,xshift=-2pt,yshift=2pt]
  at (-.707107,.408248) {$w_2$};
\node[direction label,anchor=south west,xshift=2pt,yshift=2pt]
  at (.707107,.408248) {$w_1$};
\node[direction label,anchor=north,yshift=-2pt]
  at (0,-.816497) {$w_3$};

\path[original core]
  (-.332340,-.118392) -- (.403051,-.118392) --
  (.452548,-.032660) -- (.197990,.408248) --
  (-.028284,.408248) -- cycle;

\path[target neighborhood]
  (-.473077,-.927909) -- (-.685825,-.559419) --
  (-1.111320,-.559419) -- (-1.324068,-.927909) --
  (-1.111320,-1.296398) -- (-.685825,-1.296398) -- cycle;

\draw[policy path]
  (-.332340,-.118392) --
  (-.429439,-.174452) --
  (-.439463,-.181460) --
  (-.868316,-.924255) --
  (-.886435,-.906886) --
  (-.898573,-.927909);

\filldraw[fill=orange!85!black,draw=black,line width=.5pt]
  (-.671751,-.583795) circle (2.6pt);
\filldraw[fill=red!75!black,draw=black,line width=.5pt]
  (-.898573,-.927909) circle (2.6pt);

\end{tikzpicture}
\end{minipage}\hfill
\begin{minipage}[c]{.40\textwidth}
\renewcommand{\arraystretch}{1.45}
\begin{tabular}{@{}l@{}}
\tikz[baseline=-.6ex]{\path[draw=blue!70!black,fill=blue!18,line width=1pt] (0,0) rectangle (.34,.14);}
\quad Original core $\mathcal C$
\\
\tikz[baseline=-.6ex]{\path[draw=orange!85!black,fill=orange!20,line width=1pt] (0,0) rectangle (.34,.14);}
\quad Subsidy silhouette $\mathcal S_\sigma$
\\
\tikz[baseline=-.6ex]{\path[draw=violet!70!black,fill=violet!16,densely dashed,line width=1pt] (0,0) rectangle (.34,.14);}
\quad Target neighbourhood
\\
\tikz[baseline=-.6ex]{\path[use as bounding box] (0,0) rectangle (.34,.14); \draw[gray!70!black,densely dashed,line width=1.2pt] (0,.07) -- (.34,.07);}
\quad Closest point path
\\
\tikz[baseline=-.6ex]{\path[use as bounding box] (0,0) rectangle (.34,.14); \filldraw[fill=orange!85!black,draw=black,line width=.5pt] (.17,.07) circle (2.6pt);}
\quad First contact $\bm w_\sigma$
\\
\tikz[baseline=-.6ex]{\path[use as bounding box] (0,0) rectangle (.34,.14); \filldraw[fill=red!75!black,draw=black,line width=.5pt] (.17,.07) circle (2.6pt);}
\quad Target $\bar{\bm w}$
\end{tabular}
\end{minipage}
\caption{Partial subsidy, deviation tolerance, and a path of closest implementable welfare allocations.}
\label{fig:implementation-frontier-path}
\end{figure}

In Figure \ref{fig:implementation-frontier-path}, we illustrate the distance \eqref{eq:frontierdistance} from the target to the subsidy silhouette for a three-member game. If the budget is at an intermediate level, that is, when $0<\sigma<\sigma^\star$, the orange subsidy silhouette does not yet contain the target; the smallest $\ell^\infty$ target neighbourhood which intersects the silhouette has a radius of $\Phi_\infty(\sigma)$ and first touches the silhouette at $\bm w_\sigma$. The dashed line connects the closest implementable welfare allocations for subsidy budgets between zero and $\sigma^\star$. With subsidy budget $\sigma$, the sponsor and the pricing authority can implement $\bm w_\sigma$ if the authority permits a deviation tolerance of $\Phi_\infty(\sigma)$. Full implementation of the target requires $\sigma^\star$.

For the pricing authority, $\Phi_q(\sigma)>0$ means that keeping every coalition in the pool with budget $\sigma$ requires a deviation tolerance of at least $\Phi_q(\sigma)$. By Proposition~\ref{prop:symmetriccomparison}, $\mathcal S_\sigma$ contains the top-up expansion $\mathcal C\oplus D_1(2\sigma)$, so the commitment regime may require a smaller deviation than the top-up regime with the same budget. If the authority instead fixes the tolerance $\delta\ge0$ first, the smallest budget with which the sponsor keeps every coalition in the pool is
$$\min\{\sigma\ge0:\Phi_q(\sigma)\le\delta\}.$$
 This minimum is attained because the feasible budget set includes $\sigma^\star$ and is closed by the continuity of $\Phi_q$.

\subsection{Duality and the slope of the implementation frontier}\label{sec:frontierdual}

The slope of $\Phi_q$ is the reduction in required tolerance from an additional dollar of subsidy. Unlike a zero-sum deviation, an external subsidy adds welfare to the pool, so paying a member who belongs to several blocking coalitions relaxes all of their constraints simultaneously. We compute this slope from the dual of the linear program \eqref{eq:frontier}.

In the dual, the implementation gap $g_A$ of each coalition receives a weight $\lambda_A\ge0$, and the member loads $r_i(\bm\lambda)$ are those of Section~\ref{sec:minimumsubsidy}. For each $q\in\{1,\infty\}$, let $\omega_q:\R^n\to\R_+$ be the maximum value of $\bm a^\top\bm d$ over zero-sum deviations $\bm d$ of norm at most one:
\begin{equation}\label{eq:loaddispersions}
\omega_q(\bm a)
:=
\sup_{\bm d\in D_q(1)}\bm a^\top\bm d.
\end{equation}
 In other words, 
$$\omega_1(\bm a) = \frac12\left(\max_{i\in N} a_i-\min_{i\in N} a_i\right), \qquad \omega_\infty(\bm a) = \min_{\theta\in\R}\sum_{i\in N}|a_i-\theta|.$$
 Let $m(\bm\lambda):=\max_{i\in N}r_i(\bm\lambda)$ be the maximum member load. Under a given coalition weighting, one unit of tolerance reduces the weighted implementation gap by at most $\omega_q(\bm r(\bm\lambda))$, and one dollar of subsidy reduces it by at most $m(\bm\lambda)$, the reduction from paying a member with the largest load.

\begin{theorem}\label{thm:frontierdual}
Under the assumptions of Theorem \ref{thm:frontier}, for each $q\in\{1,\infty\}$ and every $\sigma\ge0$,
\begin{equation}\label{eq:frontierdual}
\Phi_q(\sigma)
=
\max_{\substack{\bm\lambda\ge\bm0\\
\omega_q(\bm r(\bm\lambda))\le1}}
\left\{
\sum_{A\subsetneq N}\lambda_Ag_A
-\sigma m(\bm\lambda)
\right\}.
\end{equation}
The maximum is attained at one of finitely many coalition weightings, which do not depend on $\sigma$. On each linear piece of $\Phi_q$, the slope equals $-m(\bm\lambda^\star)$ for any optimal weighting $\bm\lambda^\star$ in the interior of that piece.
\end{theorem}

By Theorem~\ref{thm:frontierdual}, each feasible weighting certifies a weighted implementation gap $\sum_{A\subsetneq N}\lambda_Ag_A$ (scaled so one unit of tolerance closes at most one unit of it), of which the sponsor can eliminate at most $\sigma m(\bm\lambda)$ by paying a member with maximum load. On each linear piece, an additional dollar of subsidy therefore lowers the required tolerance by $m(\bm\lambda^\star)$. This rate exceeds one when one payment relaxes several overlapping constraints at once (for instance, in Section~\ref{sec:comparativefrontiers}, the unawareness frontier has slope $-2$ because employer~2 belongs to both blocking pairs). Conversely, $m(\bm\lambda^\star)$ can fall below one under the $\ell^\infty$ norm, because a unit zero-sum deviation can shift several coordinates simultaneously and close more of the weighted gap than one dollar paid to a single member.

Because $\Phi_q$ is convex, $m(\bm\lambda^\star)$ is nonincreasing in $\sigma$ and drops at each breakpoint until $\Phi_q(\sigma)=0$ for $\sigma\ge\sigma^\star$. When $\Phi_q(\sigma)>0$, complementary slackness implies that any member $i$ receiving a positive subsidy satisfies $r_i(\bm\lambda^\star)=m(\bm\lambda^\star)$, so the sponsor directs subsidies to members with the highest loads. When a single decision-maker trades off subsidies against tolerance by minimizing $c\sigma+\Phi_q(\sigma)$ for $c>0$, it expands the budget until $m(\bm\lambda^\star)$ falls below $c$, never exceeding $\sigma^\star$.

Each blocking coalition on its own sets a lower bound on the implementation frontier, since with one unit of tolerance, the pricing authority can transfer only a limited amount of welfare to that coalition. When the $\omega_q$ from \eqref{eq:loaddispersions} is applied to the indicator vector $\one_A$ of a nonempty proper coalition $A\subsetneq N$, the outcome is $\omega_1(\one_A)=\frac12$ and $\omega_\infty(\one_A)=\min\{|A|,n-|A|\}$. The value $\omega_q(\one_A)$ is the greatest total welfare a unit zero-sum deviation can transfer to coalition $A$. Under the $\ell^\infty$ norm, any dollar the coalition obtains must come from its complement; hence, the smaller part of the partition limits how much can be transferred. Each coalition gives a necessary condition for feasibility: if the subsidy budget is at most $\sigma$, then the pricing authority needs a tolerance of at least $(g_A-\sigma)/\omega_q(\one_A)$ to close the remaining gap whenever this amount is positive. We maximize these requirements over coalitions and obtain the lower bound in Corollary~\ref{cor:singlecoalitionbound}.

\begin{corollary}\label{cor:singlecoalitionbound}
For each $q\in\{1,\infty\}$ and $\sigma\ge0$, 
\begin{equation}\label{eq:singlecoalitionbound}
\Phi_q(\sigma)
\ge
\max\left\{
0,
\max_{\emptyset\ne A\subsetneq N}
\frac{g_A-\sigma}{\omega_q(\one_A)}
\right\}.
\end{equation}

\end{corollary}

In this bound, a dollar of subsidy lowers the requirement of a single coalition by $1/\omega_q(\one_A)$ units of tolerance. Under the $\ell^\infty$ norm, this reduction is at most one unit. The same limit applies to the slope of $\Phi_\infty$ when the optimal weighting in Theorem~\ref{thm:frontierdual} puts weight on a single coalition $A$. The constraint $\omega_\infty(\bm r(\bm\lambda))\le1$ then gives $\lambda_A\le1/\min\{|A|,n-|A|\}\le1$, so the maximum load is at most one. Under the $\ell^\infty$ norm, a slope steeper than $-1$ therefore requires positive weights on several coalitions whose constraints bind together, as in Figure \ref{fig:three-player-subsidy-bulge} and in Section \ref{sec:comparativefrontiers}.

\section{Comparing pricing rules in a self-insured pool}\label{sec:application}

We now compare the implementation costs of three pricing rules for one risk-sharing pool: actuarially fair pricing, fairness through unawareness, and discrimination-free pricing. We adapt the pool design of \citet{lindholm2022} to our cooperative game. To isolate the effect of the pricing rule, we keep the employers, their losses and preferences, and the efficient loss allocation fixed across rules. We first identify how costs move between employees and employers under each rule, and we then assess participation and the subsidy needed to keep the pool together.

\subsection{Pool setup}\label{sec:pooldata}

We consider a group of three employers who form a self-insured pool for health coverage, covering 100 employees. In our cooperative game, the members are the three employers. Each employer's loss exposure and contribution target depend on its employees, who are not members of the game. Each employer can leave on its own or join another employer to insure their combined workforces.

Employees are classified by gender and smoking status, with gender treated as the protected variable. Each employee incurs either a loss of one monetary unit or no loss. We assume that the probability of incurring a loss is $0.4$ for women who smoke, $0.3$ for women who do not smoke, $0.2$ for men who smoke and $0.1$ for men who do not smoke. Losses are independent across employees. Within either gender, the loss probability is $0.1$ higher for smokers than for nonsmokers.

We report the workforce compositions and expected losses in Table \ref{tab:composition}. In the column labels, W denotes women, M denotes men, S denotes smokers, and N denotes nonsmokers. Employer 1 has a predominantly female workforce. Employer 2 employs only smokers, two-thirds of whom are men. Employer 3 employs twenty women who smoke and twenty men who do not smoke. Women make up half the pool's employees. Their share is $45/70$ among smokers and only $5/30$ among nonsmokers. Thus, smoking status can serve as a proxy for gender. Prices set with smoking status can therefore reflect differences in gender composition even when the pricing authority prohibits the use of gender as a rating variable.

\begin{table}[ht]
\centering
\caption{Employer workforce compositions and expected losses.}
\label{tab:composition}
\begin{tabular}{@{}lrrrrrr@{}}
\toprule
Employer & Employees & W/S & W/N & M/S & M/N & Expected loss \\
\midrule
1 & 30 & 15 & 5 & 5 & 5 & 9 \\
2 & 30 & 10 & 0 & 20 & 0 & 8 \\
3 & 40 & 20 & 0 & 0 & 20 & 10 \\
\midrule
Total & 100 & 45 & 5 & 25 & 25 & 27 \\
\bottomrule
\end{tabular}
\end{table}

The employers measure the cost of their retained losses with entropic risk measures with different risk aversion parameters. They share the total loss in an optimal way: the shares minimize the sum of the employers' evaluated costs, so no other division of the total loss gives a lower sum. These optimal shares are the same under all three pricing rules. The pricing rule therefore affects only the division of the gains from pooling. We specify the risk measures in Appendix~\ref{sec:examplemodel} and compute the optimal shares and the coalition values in Appendix~\ref{sec:examplenumbers}.

\subsection{Three pricing rules}\label{sec:threetargets}

We now describe the three pricing rules. The pricing authority must apply the same prices to all 100 employees, and each employer's contribution target is the total target premium of its employees under these prices. Under actuarially fair pricing, each employee must pay the expected loss of their gender and smoking status. We denote this benchmark rule AF. Under fairness through unawareness, denoted U, the authority prohibits using gender in the premium but does not impose a proxy correction. Each employee then must pay the average loss probability of the employees in the pool who share their smoking status. Women have higher loss probabilities in this example and make up a larger proportion of the smokers than of the nonsmokers. Women's higher loss probability is therefore weighted more heavily in the average for smokers than in the average for nonsmokers. Gender consequently affects the prices indirectly through the composition of the smoking categories, even though gender is not a rating variable under this rule. This indirect effect is the proxy effect.

To remove the proxy effect, we construct the prices with one gender distribution for both smoking categories, following the construction of \citet{lindholm2022}. We denote this discrimination-free pricing rule by DF. In both smoking categories, we average the two gender-specific loss probabilities using the pool's gender distribution, with equal weights for women and men. Both prices use the same gender weights, so smokers pay $0.1$ more than nonsmokers, the same difference as within each gender. Under this correction, women and men can still have different average premiums when they have different proportions of smokers. We report the employee prices and employer contributions in Table \ref{tab:targets} and derive them in Appendix~\ref{sec:examplenumbers}.

\begin{table}[ht]
\centering
\caption{Employee prices and employer contribution targets.}
\label{tab:targets}
\begin{tabular}{@{}lrrrrrrr@{}}
\toprule
& \multicolumn{4}{c}{Price per employee} & \multicolumn{3}{c}{Employer contribution} \\
\cmidrule(lr){2-5}\cmidrule(l){6-8}
Rule & W/S & W/N & M/S & M/N & 1 & 2 & 3 \\
\midrule
AF & 0.40 & 0.30 & 0.20 & 0.10 & 9.00 & 8.00 & 10.00 \\
U & 0.3286 & 0.1333 & 0.3286 & 0.1333 & 7.9048 & 9.8571 & 9.2381 \\
DF & 0.30 & 0.20 & 0.30 & 0.20 & 8.00 & 9.00 & 10.00 \\
\bottomrule
\end{tabular}
\end{table}

Under unawareness, employer 2 must contribute $1.8571$ more than its expected loss, and employers 1 and 3 together contribute the same amount less than theirs. Employer 2 employs only smokers, two-thirds of them men. It must pay the smoker price of the whole pool, where women make up 45 of the 70 smokers, so its excess premium is a cross-subsidy to employers 1 and 3. Under discrimination-free pricing, this cross-subsidy falls to $1.00$ and goes only to employer 1. Employer 3's total contribution equals its expected loss, because the price reductions for its women who smoke offset the increases for its men who do not smoke.

The total target premium attributed to women is $19.50$ under actuarially fair pricing, $15.4524$ under unawareness, and $14.50$ under discrimination-free pricing. Women therefore pay less under discrimination-free pricing than under unawareness, yet less money moves between employers, because part of the redistribution stays within employer 3. To assess participation, we must distinguish the protection employees receive through prices from the gains retained by employers and their coalitions, who decide whether to remain in the pool. For the participation analysis, only the vector of employer contributions matters. Each pricing rule determines one such vector, which the pricing authority imposes on the employers, and we treat this vector as a fixed input. We explain where the numbers come from in Appendix~\ref{sec:examplenumbers}, but the analysis applies in the same way to any contribution vector imposed by a pricing authority.

\subsection{Participation audits}\label{sec:audits}

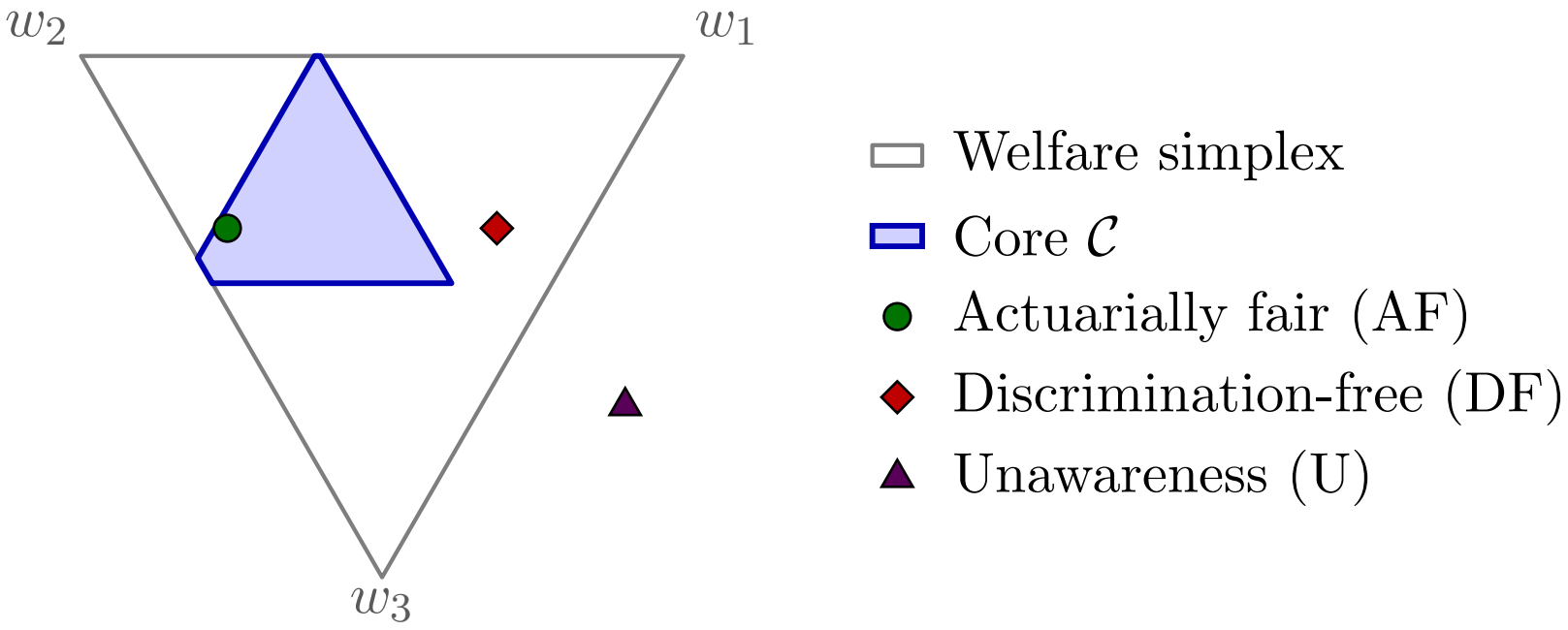
\begin{figure}[ht]
\centering
\begin{tikzpicture}[
  x=1.3cm, y=1.3cm,
  direction label/.style={font=\normalsize,inner sep=2pt,text=gray!70!black},
  legend text/.style={font=\normalsize,anchor=west,inner sep=0pt},
  welfare simplex/.style={draw=gray!70!black,line width=.8pt,line join=round,
    opacity=.78},
  marker/.style={draw=black,line width=.5pt,inner sep=0pt},
  af marker/.style={marker,circle,fill=green!45!black,minimum size=5.2pt},
  df marker/.style={marker,diamond,fill=red!75!black,minimum size=6.4pt},
  u marker/.style={marker,regular polygon,regular polygon sides=3,
    fill=violet!70!black,minimum size=7pt}
]
\path[welfare simplex]
  (1.580092373,0.912266757) -- (-1.580092373,0.912266757) -- (0.000000000,-1.824533513) -- cycle;
\path[draw=blue!70!black,fill=blue!18,line width=1.1pt,line join=round]
  (0.364036709,-0.280872065) -- (-0.324822311,0.912266757) -- (-0.354299169,0.912266757) -- (-0.967195771,-0.149301297) -- (-0.891233353,-0.280872065) -- cycle;

\node[direction label,anchor=south west] at (1.580092373,0.912266757) {$w_1$};
\node[direction label,anchor=south east] at (-1.580092373,0.912266757) {$w_2$};
\node[direction label,anchor=north] at (0.000000000,-1.824533513) {$w_3$};

\node[af marker] at (-0.812063953,0.007731472) {};
\node[df marker] at (0.602149609,0.007731472) {};
\node[u marker] at (1.275584639,-0.925407478) {};

\coordinate (legend) at ([xshift=7mm]current bounding box.east);
\begin{scope}[shift={(legend)},x=1cm,y=1cm]
  \path[welfare simplex] (0,1.03) rectangle (0.34,1.17);
  \node[legend text] at (0.54,1.1) {Welfare simplex};
  \path[draw=blue!70!black,fill=blue!18,line width=1.1pt] (0,0.48) rectangle (0.34,0.62);
  \node[legend text] at (0.54,0.55) {Core $\mathcal C$};
  \node[af marker] at (0.17,0) {};
  \node[legend text] at (0.54,0) {Actuarially fair (AF)};
  \node[df marker] at (0.17,-0.55) {};
  \node[legend text] at (0.54,-0.55) {Discrimination-free (DF)};
  \node[u marker] at (0.17,-1.1) {};
  \node[legend text] at (0.54,-1.1) {Unawareness (U)};
\end{scope}
\end{tikzpicture}
\caption{The core and three target welfare allocations for the numerical example.}
\label{fig:three-target-geometry}
\end{figure}

For each coalition $A$, the value $\nu(A)$ is the reduction in its members' total evaluated cost when they share their losses instead of insuring separately, and $\nu(\{i\})=0$ for each employer $i\in\{1,2,3\}$. The grand coalition generates $\nu(N)=2.2346$. The coalition values do not depend on the pricing rule, so we assess all three targets against one core. Each employer's target welfare equals its reduction in risk loading under actuarially fair pricing minus its excess premium, that is, the amount by which its contribution target exceeds its expected loss. We defer the detailed calculations to Appendix~\ref{sec:examplenumbers}. In Table \ref{tab:threeaudit}, we report the coalition values and the implementation gaps $g_A=\nu(A)-\bar w(A)$ from Definition \ref{def:gap}. A positive entry means that the coalition receives less welfare under the target than it could obtain outside the pool, so the coalition would prefer to leave. In Figure \ref{fig:three-target-geometry}, we plot these targets relative to the core.

\begin{table}[ht]
\centering
\caption{Implementation gaps under the three pricing rules.}
\label{tab:threeaudit}
\begin{tabular}{@{}lrrrr@{}}
\toprule
$A$ & $\nu(A)$ & $g_A^{\mathrm{AF}}$ & $g_A^{\mathrm{U}}$ & $g_A^{\mathrm{DF}}$ \\
\midrule
$\{1\}$   & 0      & $-0.1738$ & $-1.2690$ & $-1.1738$ \\
$\{2\}$   & 0      & $-1.3222$ & $ 0.5349$ & $-0.3222$ \\
$\{3\}$   & 0      & $-0.7385$ & $-1.5005$ & $-0.7385$ \\
$\{1,2\}$ & 1.2604 & $-0.2356$ & $ 0.5263$ & $-0.2356$ \\
$\{1,3\}$ & 0.8668 & $-0.0456$ & $-1.9027$ & $-1.0456$ \\
$\{2,3\}$ & 1.3470 & $-0.7138$ & $ 0.3814$ & $ 0.2862$ \\
\bottomrule
\end{tabular}
\end{table}

The actuarially fair target is in the core and requires neither a subsidy nor a deviation. Under unawareness, employer 2 has a gap of $0.5349$: its contribution increases by $1.8571$, which exceeds its reduction in risk loading of $1.3222$, so it would prefer to insure alone. Under discrimination-free pricing, every employer is individually rational, but the pair $\{2,3\}$ still blocks, so checking individual rationality alone is not enough.

In Figure \ref{fig:three-target-geometry}, the grey triangle is the nonnegative welfare simplex (individual rationality), and the blue region is the core. The actuarially fair target lies in the core. The unawareness target lies outside the nonnegative welfare simplex because employer 2 has negative welfare. The discrimination-free target lies inside the simplex but outside the core because employers 2 and 3 can gain by leaving together.

\subsection{Implementation frontiers}\label{sec:comparativefrontiers}

To measure the largest contribution deviation that any employer must accept, we use the $\ell^\infty$ norm from Section \ref{sec:implementationfrontier} at the employer level, writing $\Phi:=\Phi_\infty$. For a subsidy budget $\sigma$, we consider the contribution deviations under which the sponsor, with a subsidy within that budget, keeps every coalition in the pool. Among these deviations, $\Phi(\sigma)$ is the smallest possible value of the largest absolute deviation from an employer's contribution target. Solving the linear program \eqref{eq:frontier}, we obtain
\begin{equation}\label{eq:threefrontiers}
\begin{aligned}
\Phi^{\mathrm{AF}}(\sigma)&=0,\\
\Phi^{\mathrm{U}}(\sigma)&=\max\left\{0.907692-2\sigma,\ 0.534908-\sigma,\ 0\right\},\\
\Phi^{\mathrm{DF}}(\sigma)&=\max\left\{0.286193-\sigma,\ 0\right\}.
\end{aligned}
\end{equation}
Without a subsidy, the smallest feasible bound on each employer's contribution deviation is $0.9077$ under unawareness and $0.2862$ under discrimination-free pricing. The minimum subsidy that implements each target with no deviation is $0.5349$ under unawareness and $0.2862$ under discrimination-free pricing. Implementing discrimination-free pricing therefore requires $46.5\%$ less external subsidy than implementing unawareness, even though women pay lower aggregate target premiums under it. Unlike unawareness, discrimination-free pricing removes the proxy effect, and yet it is cheaper to implement in this pool. This ordering depends on the calibration. With other calibrations, discrimination-free pricing can require a larger subsidy than unawareness. The required subsidy depends on the employers' pooling gains, how those gains are redistributed under the pricing rule, and what their coalitions could obtain outside the pool.

\begin{figure}[ht]
\centering
\begin{tikzpicture}
\begin{axis}[
  width=3.65in, height=1.5in, scale only axis,
  xmin=0, xmax=0.62, ymin=0, ymax=1.00,
  xlabel={Subsidy budget $\sigma$}, ylabel={$\Phi(\sigma)$},
  xtick={0,0.2,0.4,0.6}, ytick={0,0.2,0.4,0.6,0.8,1},
  scaled ticks=false, tick label style={font=\small},
  label style={font=\normalsize},
  axis lines=left, axis line style={gray!70!black}, clip=false,
  legend style={font=\normalsize,draw=none,fill=none,
                at={(.97,.97)},anchor=north east},
  legend cell align=left
]
\addplot[violet!70!black,line width=.6pt,opacity=.5,forget plot] coordinates {(0.000000000,0.907692203) (0.453846102,0.000000000)};
\addplot[violet!70!black,line width=.6pt,opacity=.5,forget plot] coordinates {(0.000000000,0.534907881) (0.534907881,0.000000000)};
\addplot[violet!70!black,very thick] coordinates {(0.000000000,0.907692203) (0.372784322,0.162123559) (0.534907881,0.000000000) (0.620000000,0.000000000)};
\addlegendentry{U}
\addplot[red!75!black,very thick,dashed] coordinates {(0.000000000,0.286193147) (0.286193147,0.000000000) (0.620000000,0.000000000)};
\addlegendentry{DF}
\addplot[green!45!black,very thick,densely dotted] coordinates {(0,0) (0.62,0)};
\addlegendentry{AF}
\node[font=\normalsize,text=violet!70!black,anchor=south west,inner sep=2pt] at (axis cs:0.186392,0.534908) {slope $-2$};
\node[font=\normalsize,text=violet!70!black,anchor=south west,inner sep=2pt] at (axis cs:0.453846,0.081062) {slope $-1$};
\end{axis}
\end{tikzpicture}
\caption{Implementation frontiers for the three pricing rules. The thin lines extend the two affine pieces of the frontier under unawareness, and this frontier is the maximum of zero and these lines.}
\label{fig:three-target-frontiers}
\end{figure}
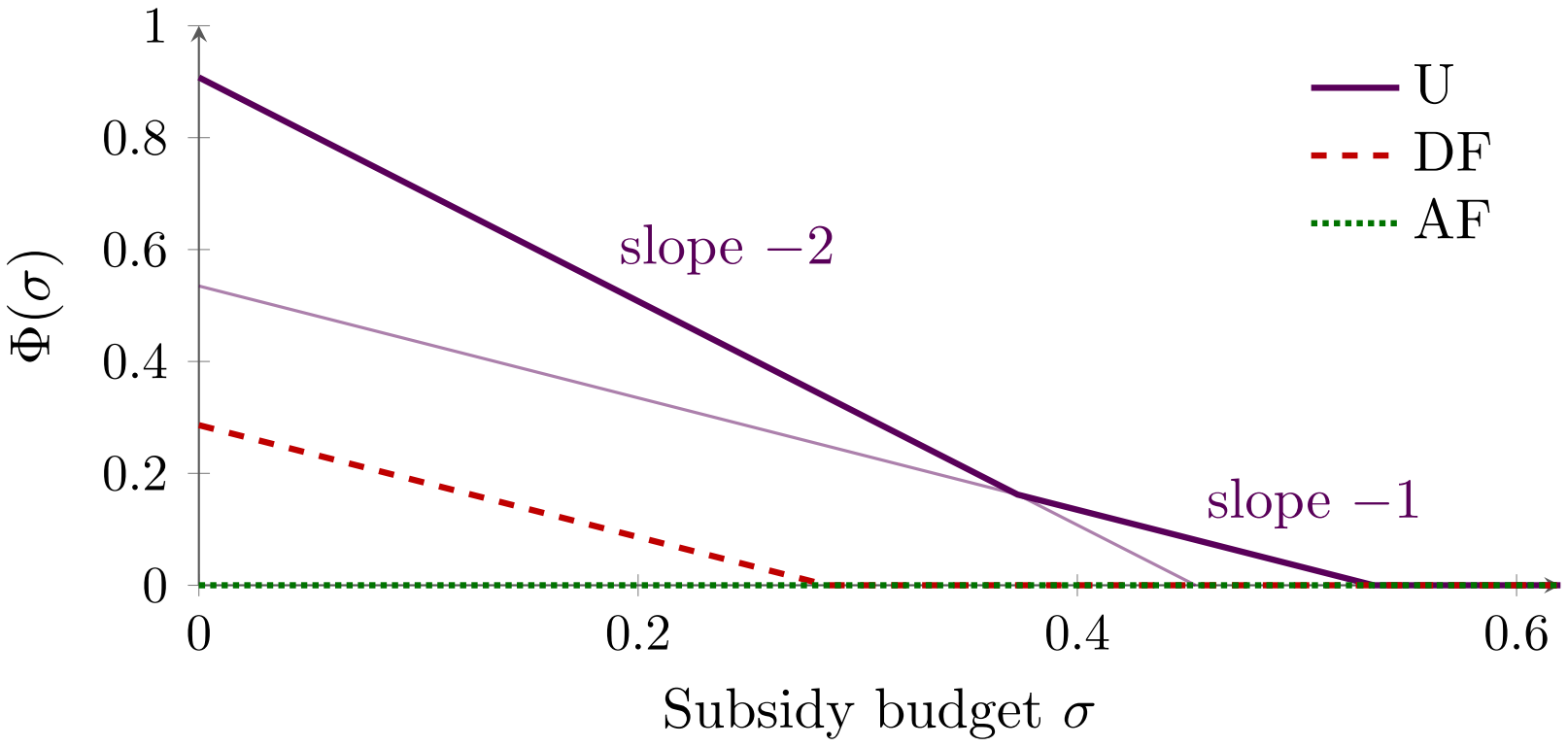

In Figure \ref{fig:three-target-frontiers}, we plot the three implementation frontiers. At every budget below $0.5349$, the implementation frontier under discrimination-free pricing lies below the implementation frontier under unawareness. For example, suppose the sponsor has a subsidy budget of $0.30$. The sponsor and the authority can then implement discrimination-free prices with no deviation, using only $0.2862$ of the budget. Under unawareness, even after the sponsor spends the full $0.30$, the authority must still allow employer contribution deviations of up to $0.3077$. An authority that seeks to remove the proxy effect of gender through smoking status therefore needs less intervention with the discrimination-free target, at every budget, in this pool.

The slope of the implementation frontier under unawareness changes because different participation constraints bind at different budgets. At small budgets, the constraints of the two blocking pairs containing employer 2 bind. A dollar paid to employer 2 reduces each pair's remaining gap by one dollar. When we add the two pairs' welfare deviations, we count employer 2 twice and each other employer once. The welfare deviations across the three employers sum to zero, so the sum of the two pair deviations equals employer 2's deviation. Employer 2's deviation must therefore cover the sum of the two remaining implementation gaps. The payment reduces both gaps, so it reduces the required maximum contribution deviation by two dollars. From a budget of $0.3728$, employer 2's individual participation constraint binds instead, each additional dollar reduces the required deviation by one dollar, and the slope becomes $-1$. The sponsor pays the whole minimum subsidy to employer 2.

Under discrimination-free pricing, the sponsor has more discretion over how the subsidy is distributed. Employers 2 and 3 form the only blocking coalition, so the sponsor can split $0.2862$ between them in any nonnegative proportions to close their joint implementation gap and implement the target.

From this example, we can measure the saving from the commitment regime relative to the top-up regime. Suppose first that the employers agree on a division in the core and that the sponsor then compensates each employer for its loss relative to that division, as in the top-up regime of Section \ref{sec:subsidysilhouette}. Implementing the unawareness target then costs $0.9077$, half the target's $\ell^1$ distance from the core. Suppose instead that the sponsor uses the commitment regime and announces a subsidy for the pool before the employers divide the welfare, so that the employers negotiate their division with the subsidy already available. Implementing the same target then costs only $0.5349$. For the same pricing rule, the commitment regime therefore saves $0.3728$.

\section{Conclusion}\label{sec:discussion}

We study whether a group that creates value together can keep all its members when a decision-maker prescribes how they share the benefits and the costs. When the prescribed welfare allocation fails the participation test, a sponsor can pay a subsidy on the condition that the group stays together, and the decision-maker can tolerate a deviation from the target. The sponsor subsidizes only the grand coalition, so every smaller coalition keeps its original option. By Proposition~\ref{prop:symmetriccomparison}, committing a subsidy to the pool before the members agree on a division (the commitment regime) never costs more than topping up individual members after they agree (the top-up regime). The implementation frontier gives, for each subsidy budget, the smallest tolerance that keeps every coalition in the pool. By Theorem~\ref{thm:frontierdual}, on each linear piece of the implementation frontier, the slope is minus the maximum member load of the optimal coalition weighting. Under the $\ell^\infty$ norm, a dollar of subsidy therefore saves more than one unit of tolerance only when several coalition constraints bind together, and less than one unit when the maximum load is below one. Further subsidy stops helping once the required tolerance reaches zero. This setup has many applications, such as joint purchasing arrangements, supply chains and sovereign disaster pools. We apply the results to risk sharing, where a pricing authority prescribes premiums. This application has practical implications because regulators often impose fairness requirements on insurance premiums, and with our results, regulators can measure the cost of keeping the pool together.

In the application, we consider a setup in which women pay lower aggregate target premiums under discrimination-free pricing than under unawareness, and the discrimination-free target needs a smaller external subsidy. We note that this comparison holds for our calibration only, and other calibrations can reverse it. In our calibration, correcting the proxy effect moves less money between the employers, which lowers the cost of sustaining the pool. Every employer has positive welfare under the discrimination-free target, but a pair can still gain by leaving together, so checking individual participation is not enough. With the application, we show that the cost of implementing a pricing rule depends on the composition of the contracting members and their coalition outside options. Under the unawareness target, the commitment regime costs less than the top-up regime. Before imposing a pricing rule or a restriction on rating variables, a regulator can use this comparison to decide how to organize the subsidy so that the pool stays together at the lowest cost, or to choose a pricing rule that is cheaper to implement.

With the implementation frontier, a pricing authority can base its choice between pricing rules on the resources needed to implement each rule, and not only on normative criteria. A pricing rule that is fair on an insurer's portfolio may fail to be fair on the wider market population, because the portfolio is a selected sample \citep{cote2024}, and to construct discrimination-free premiums, it is necessary to have information on protected attributes \citep{lindholm2022}. If the law prohibits collecting that information, the pricing authority must develop both the pricing rule and the participation audit using only legally available variables \citep{freeshuang2023,fahrenwaldt2024}. Other fairness criteria restrict the causal effect of the protected variable \citep{cote2025causal}, decisions based on risk measures \citep{huangpesenti2025}, or the pricing measure \citep{miaopesenti2026}, and \citet{boonen2026} balance several fairness criteria against predictive accuracy. For each fairness criterion, the authority must specify the set of acceptable targets before we can analyze participation.
The two ways of paying subsidies correspond to two distinct policy regimes. Under the top-up regime (ex post compensation), the original agreement is the welfare benchmark, and the sponsor compensates members for their losses relative to that agreement. This approach involves only minor institutional changes and simple accounting. In contrast, under the commitment regime (ex ante commitment), the sponsor commits resources to the entire pool, and members then adjust their transfers and premiums in light of the increased value of the grand coalition. With the same budget, the sponsor reaches under this regime every welfare allocation that it reaches under the top-up regime, and in the application the sponsor needs $41\%$ less subsidy under unawareness. Under the commitment regime, the sponsor can also reduce either the subsidy level or the deviation tolerance required for discrimination-free premiums. This regime may also require more negotiation and coordination, since the members must reopen their agreement once the subsidy is available. The subsidy silhouette is the relevant expansion of the core when the sponsor can commit a subsidy before the members negotiate their final welfare allocation. The top-up expansion applies when the sponsor's compensation keeps some original core allocation as a welfare floor. The choice between the two regimes therefore depends on both implementation costs and the institutional capacity to reopen and coordinate the bargain.

\section*{Acknowledgements}

We thank Olivier C\^ot\'e for pointing us to \citet{donahuebarocas2021}. CBW gratefully acknowledges financial support from the Natural Sciences and Engineering Research Council of Canada (RGPIN-2025-06879).

\bibliographystyle{apalike}
\bibliography{ref}

\clearpage
\appendix

\section{Risk sharing as a cooperative game}\label{sec:setup}

We recall the risk-sharing setup of \citet{blierwong2026}, from which we derive the TU game and the target welfare allocation used in the main text, and we refer to that paper for details and proofs.

\subsection{The game and the target welfare allocation}\label{sec:riskgame}

Let $(\Omega, \mathcal{F}, \P)$ be an atomless probability space and let $\X := L^\infty(\Omega, \mathcal{F}, \P)$ be the space of bounded losses; the results extend to $\X = L^p(\Omega, \mathcal{F}, \P)$ for $p\in[1,\infty)$ when each $\rho_i$ is real-valued on $L^p$ \citep{filipovicsvindland2008}. Member $i\in N$ has an endowment $\zeta_i \in \X$, coalition $A\subseteq N$ holds $X_A := \sum_{i \in A} \zeta_i$, and $X:=X_{N}$ is the total loss of the pool. The feasible loss allocations of coalition $A$ are
$$\A_A(X_A):=\left\{(X_i)_{i\in A}\in\X^A:\sum_{i\in A}X_i=X_A\right\}.$$

\begin{assumption}\label{ass:standing}
For every $i\in N$, the functional $\rho_i:\X\to\R$ is monotone, cash additive, convex, law invariant, and is normalized so that $\rho_i(0)=0$.
\end{assumption}

The cost of coalition $A$ is the inf-convolution \citep{barrieu2005}
\begin{equation}\label{eq:infconv}
C(A) := \dsquare_{i \in A} \rho_i (X_A) = \inf \left\{ \sum_{i \in A} \rho_i(X_i) : \bm{X} \in \A_A(X_A) \right\}, \qquad A\subseteq N.
\end{equation}
 Under Assumption~\ref{ass:standing}, the infimum is attained \citep{filipovicsvindland2008}, and we write $\Opt(X)$ for the set of efficient loss allocations of $X$. The gain from pooling
\begin{equation}\label{eq:gaingame}
\nu(A) := \sum_{i \in A} \rho_i(\zeta_i) - C(A), \qquad A\subseteq N,
\end{equation}
 defines a zero-normalized and totally balanced TU game \citep{blierwong2026}. Members also exchange a deterministic participation transfer $\bm{\pi}\in\R^n$, where member $i$ pays $\pi_i$ to the pool if $\pi_i>0$. The transfer is zero-sum when $\pi(N)=0$. By cash additivity, member $i$'s welfare gain from the loss allocation $\bm X$ and the transfer $\bm\pi$ is
\begin{equation}\label{eq:welfare}
w_i(\bm X,\bm \pi) := \rho_i(\zeta_i) - \rho_i(X_i + \pi_i) = \rho_i(\zeta_i) - \rho_i(X_i) - \pi_i, \qquad i \in N.
\end{equation}
 With transfers, the members therefore divide the gain without changing the efficient allocation of losses \citep[Section~4.1]{barrieu2005}. For $\bm X\in\Opt(X)$ and a zero-sum $\bm\pi$, the welfare gains sum to $\nu(N)$, and the welfare allocation lies in $\Core(\nu)$ if and only if
\begin{equation}\label{eq:capacity}
\pi(A) \le C(A)-\sum_{i\in A}\rho_i(X_i),
\qquad A\subsetneq N.
\end{equation}
 The right-hand side is the transfer capacity of coalition $A$, the coalition's largest voluntary payment.

Fix $\bm X\in\Opt(X)$. The pricing rule imposes on member $i$ the target premium $\eta(\zeta_i)$ for its loss $\zeta_i$. The pricing functional $\eta$ may depend on the composition of the whole pool, as in Appendix~\ref{sec:examplemodel}, and it must be self-financing: $\sum_{i\in N}\eta(\zeta_i)=\E[X]$. After pooling, member $i$ bears the share $X_i$, and its target transfer is
\begin{equation}\label{eq:benchmarktransfer}
\bar\pi_i:=\eta(\zeta_i)-\E[X_i],
\qquad i\in N.
\end{equation}
 The target transfer is the part of member $i$'s premium that does not cover the expected value of its own share. Member $i$ bears $X_i$ itself, so only the premium above $\E[X_i]$ goes to the other members. A positive transfer means that member $i$ pays the other members, and a negative transfer means that the other members pay member $i$. Since $\sum_{i\in N}\eta(\zeta_i)=\E[X]=\sum_{i\in N}\E[X_i]$, the target transfer is zero-sum, and the target welfare allocation $\bar{\bm w}:=\bm w(\bm X,\bar{\bm\pi})$ lies on $\mathcal E_0$.

We substitute \eqref{eq:benchmarktransfer} into \eqref{eq:welfare} and separate the effect of the pricing rule from that of the risk allocation:
\begin{equation}\label{eq:targetwelfare}
\bar w_i=\underbrace{\rho_i(\zeta_i)-\E[\zeta_i]-\left(\rho_i(X_i)-\E[X_i]\right)}_{\text{reduction in risk loading from pooling}}-\underbrace{\left(\eta(\zeta_i)-\E[\zeta_i]\right)}_{\text{excess premium}},
\qquad i\in N.
\end{equation}
 The risk loading $\rho_i(Y)-\E[Y]$ is the amount by which member $i$'s evaluated cost of a loss $Y$ exceeds its expected value. The first term in \eqref{eq:targetwelfare} is the reduction in member $i$'s risk loading from pooling. This reduction depends only on the efficient allocation and the risk measures, not on the pricing rule. The excess premium is the amount by which member $i$'s target premium exceeds the expected value of its own loss $\zeta_i$. It depends only on the pricing rule. Under actuarially fair premiums $\eta(\zeta_i)=\E[\zeta_i]$, the excess premium is zero, so each member keeps its full reduction in risk loading. Member $i$ is individually rational, $\bar w_i\ge0$, if and only if its excess premium is at most its reduction in risk loading.

By \eqref{eq:gaingame} and \eqref{eq:welfare}, the target implementation gap of Definition~\ref{def:gap} is the target transfer minus the transfer capacity:
\begin{equation}\label{eq:riskgap}
g_A=\nu(A)-\bar w(A)
=\bar\pi(A)-\left(C(A)-\sum_{i\in A}\rho_i(X_i)\right).
\end{equation}
 Another zero-sum transfer $\bm\pi$ gives the welfare allocation $\bar{\bm w}+\bm d$ with $\bm d:=\bar{\bm\pi}-\bm\pi$, so a tolerance on welfare is a tolerance on premiums, and under the $\ell^\infty$ norm, the tolerance is the largest individual premium deviation. With a contingent subsidy $\bm z\ge\bm0$, coalition $A$ stays in the pool if and only if $d(A)+z(A)\ge g_A$, which is the coalition constraint in \eqref{eq:frontier}. By Theorems~\ref{thm:frontier} and~\ref{thm:frontierdual} with $q=\infty$, the implementation frontier is therefore measured in premium units.

\subsection{Entropic risk measures and pricing rules}\label{sec:examplemodel}

For the application in Section~\ref{sec:application}, we specialize the game of Appendix~\ref{sec:riskgame} to entropic risk measures and to three pricing rules based on gender and smoking status. Employee $k$ of the pool has a loss $B_k\in\{0,1\}$ in monetary units, and $\P(B_k=1)$ is the loss probability of the employee's gender and smoking status in Section~\ref{sec:pooldata}. Let $K_i$ be the set of employees of employer $i$. The losses are independent, and the endowment of employer $i$ is $\zeta_i=\sum_{k\in K_i}B_k$, the total loss of its employees. For each employer $i$, let $\gamma_i>0$ and set
\begin{equation}\label{eq:entropic}
\rho_i(Y):=\frac{1}{\gamma_i}\log\E\left[\exp(\gamma_iY)\right].
\end{equation}
 The parameter $\gamma_i$ is the risk aversion of employer $i$. Entropic risk measures satisfy Assumption \ref{ass:standing}, and the inf-convolution \eqref{eq:infconv} has a closed form \citep{borch1962,barrieu2005}. For each coalition $A$, let $\gamma_A:=(\sum_{i\in A}\gamma_i^{-1})^{-1}$. Then
\begin{equation}\label{eq:entropiccoalition}
C(A)=\frac{1}{\gamma_A}\sum_{i\in A}\sum_{k\in K_i}\log\left(1+\P(B_k=1)\left(\exp(\gamma_A)-1\right)\right),
\qquad
X_i=\frac{\gamma_A}{\gamma_i}X_A,\quad i\in A,
\end{equation}
 and the proportional allocation attains the infimum. The division of the random loss in \eqref{eq:entropiccoalition} is unique in the sense that efficient loss allocations differ only by deterministic side payments that sum to zero; consequently, each contribution target yields a single target welfare allocation.

We now define the three pricing rules of Section~\ref{sec:threetargets}. For gender $g\in\{\mathrm W,\mathrm M\}$ and smoking status $s\in\{\mathrm S,\mathrm N\}$, let $e_i(g,s)$ be the count of employees of type $(g,s)$ at employer $i$. A pricing rule imposes the price $h(g,s)$ on each employee of type $(g,s)$, and the contribution target of employer $i$ is the total price of its employees,
\begin{equation}\label{eq:contributiontarget}
\eta(\zeta_i)=\sum_{g\in\{\mathrm W,\mathrm M\}}\sum_{s\in\{\mathrm S,\mathrm N\}}e_i(g,s)\,h(g,s),
\qquad i\in\{1,2,3\}.
\end{equation}
These contribution targets are the target premiums in \eqref{eq:benchmarktransfer}.

The three rules differ only in the price $h(g,s)$. Let $G$, $S$ and $B$ be the gender, smoking status and loss of an employee drawn uniformly from the pool, independently of the losses. The actuarially fair, unawareness and discrimination-free prices are
\begin{align*}
h^{\mathrm{AF}}(g,s)&=\P(B=1\mid G=g,\,S=s),\\
h^{\mathrm{U}}(g,s)&=\P(B=1\mid S=s),\\
h^{\mathrm{DF}}(g,s)&=\sum_{g'\in\{\mathrm W,\mathrm M\}}\P(B=1\mid G=g',\,S=s)\,\P(G=g').
\end{align*}
The actuarially fair price depends on both rating variables, so the actuarially fair contribution target of employer $i$ is its expected loss $\E[\zeta_i]$. The other two prices depend on smoking status only. The unawareness price is an employee's expected loss given smoking status, computed with the pool's distribution of gender among the employees who share that smoking status. The discrimination-free price is the average of the same two loss probabilities, weighted by the pool's overall gender distribution, as in \citet{lindholm2022}.

In the discrimination-free formula, the modeller must choose the gender distribution that weights the loss probabilities \citep[Remark~7]{lindholm2022}. We compute the prices from the composition of the whole pool because the pricing authority must apply the same prices to all employees of the pool. The employees are policyholders of the pool, and an employer's contribution target is the total premium of its employees under these prices.

All three rules are self-financing: under each rule, the contribution targets sum to the expected total loss $\E[X]$. Under unawareness, this holds in every pool, because the smokers' prices sum to the smokers' expected losses and the nonsmokers' prices sum to the nonsmokers' expected losses. Under discrimination-free pricing, it holds here for two reasons. The discrimination-free prices are computed with the pool's own gender distribution, and the loss probabilities are additive in gender and smoking status, since a smoker's loss probability exceeds that of a nonsmoker of the same gender by $0.1$. In other pools, the discrimination-free premiums may differ in total from the expected loss \citep{lindholm2022}, and the pricing authority must rebalance them to obtain a self-financing target.

In \eqref{eq:benchmarktransfer}, the share $X_i$ is valued at its expected value $\E[X_i]$, whatever the pricing rule. Valuing the shares with the pool's prices gives the same amounts. The share $X_i$ is the fraction $\gamma_N/\gamma_i$ of the total loss $X$, and under each of the three pricing rules the premiums of all employees sum to $\E[X]$. The same fraction of this total premium is $\E[X_i]$. A change of pricing rule therefore changes only the premiums for the losses that the employers bring to the pool.

A coalition that leaves forms its own pool and is no longer bound by the pool's prices. We use this setup for a rule that applies only within the pool, for example when the pool's governing body sets it or when the leavers can insure outside the regulated market. The prices therefore affect the participation analysis only through the target welfare allocation of the grand coalition. If the rule also bound every pool that the leavers could form, the game would be different. Each coalition would apply the rule to its own composition. Its total gain would still be $\nu(A)$, because under self-financing prices money only moves among its members, but the members would have to divide this gain according to the rule. A coalition would then block the target only if every member gains under this fixed division. Each coalition constraint would then require at least one member not to gain, so the set of implementable allocations can be nonconvex, and computing the implementation frontier requires a mixed-integer program.

\subsection{Calculations for the three-employer pool}\label{sec:examplenumbers}

With the risk aversions $\bm\gamma=(0.2,0.5,0.3)$, we derive every number of the application in Section~\ref{sec:application}. We start with the coalition values. For the grand coalition, $\gamma_N=3/31$, and the employers bear the shares $X_i=(\gamma_N/\gamma_i)X$, that is, the fractions $15/31$, $6/31$ and $10/31$ of the total loss $X$. These shares are the same under all three pricing rules. Since $\rho_i(X_i)=\frac{1}{\gamma_i}\log\E[\exp(\gamma_NX)]$, the evaluated cost of each employer's share is the same fraction $\gamma_N/\gamma_i$ of the pool's cost $C(N)$. In Table~\ref{tab:employerquantities}, we report, for each employer, the expected loss and standalone cost of its endowment and the expected value and evaluated cost of its share. The last column is the reduction in risk loading from \eqref{eq:targetwelfare}, $\rho_i(\zeta_i)-\E[\zeta_i]-(\rho_i(X_i)-\E[X_i])$. For employer 2, the risk loading falls from $9.4938-8=1.4938$ alone to $5.3973-5.2258=0.1715$ in the pool, a reduction of $1.3222$. Employer 2 is therefore individually rational if and only if its excess premium is at most $1.3222$. This condition holds under actuarially fair and discrimination-free pricing and fails under unawareness.

\begin{table}[ht]
\centering
\caption{Employer-level quantities in the three-employer pool.}
\label{tab:employerquantities}
\begin{tabular}{@{}lrrrrrr@{}}
\toprule
Employer & $\E[\zeta_i]$ & $\rho_i(\zeta_i)$ & $\gamma_N/\gamma_i$ & $\E[X_i]$ & $\rho_i(X_i)$ & Loading reduction \\
\midrule
1 & 9 & 9.6026 & 15/31 & 13.0645 & 13.4933 & 0.1738 \\
2 & 8 & 9.4938 & 6/31 & 5.2258 & 5.3973 & 1.3222 \\
3 & 10 & 11.0244 & 10/31 & 8.7097 & 8.9956 & 0.7385 \\
\midrule
Total & 27 & 30.1208 & 1 & 27 & 27.8862 & 2.2346 \\
\bottomrule
\end{tabular}
\end{table}

We apply \eqref{eq:entropiccoalition} to every coalition with at least two members and report the results in Table~\ref{tab:coalitionvalues}. By \eqref{eq:gaingame}, the value $\nu(A)$ is the sum of the members' standalone costs minus the coalition's cost $C(A)$. For example, employers 2 and 3 have $\gamma_{\{2,3\}}=(2+10/3)^{-1}=3/16$. Pooling lowers their total evaluated cost from $9.4938+11.0244=20.5182$ to $C(\{2,3\})=19.1712$, so $\nu(\{2,3\})=1.3470$.

\begin{table}[ht]
\centering
\caption{Coalition costs and values in the three-employer pool.}
\label{tab:coalitionvalues}
\begin{tabular}{@{}lrrrr@{}}
\toprule
Coalition $A$ & $\gamma_A$ & $\sum_{i\in A}\rho_i(\zeta_i)$ & $C(A)$ & $\nu(A)$ \\
\midrule
$\{1,2\}$   & 1/7  & 19.0964 & 17.8360 & 1.2604 \\
$\{1,3\}$   & 3/25 & 20.6271 & 19.7603 & 0.8668 \\
$\{2,3\}$   & 3/16 & 20.5182 & 19.1712 & 1.3470 \\
$\{1,2,3\}$ & 3/31 & 30.1208 & 27.8862 & 2.2346 \\
\bottomrule
\end{tabular}
\end{table}

With the counts of Table~\ref{tab:composition}, every smoker must pay $(45\times0.4+25\times0.2)/70=0.3286$ under unawareness, and every nonsmoker must pay $(5\times0.3+25\times0.1)/30=0.1333$. The pool has 50 women and 50 men, so the discrimination-free prices are $(0.4+0.2)/2=0.30$ for smokers and $(0.3+0.1)/2=0.20$ for nonsmokers. Employer 1 has 20 smokers and 10 nonsmokers. Its contribution target is therefore $20\times0.3286+10\times0.1333=7.9048$ under unawareness and $20\times0.30+10\times0.20=8.00$ under discrimination-free pricing. The other entries of Table~\ref{tab:targets} follow in the same way.

We obtain each target welfare allocation from \eqref{eq:targetwelfare}. Under actuarially fair pricing, every excess premium is zero, so the target welfare of each employer is its reduction in risk loading in Table~\ref{tab:employerquantities}. Under the other two rules, we subtract each employer's excess premium $\eta(\zeta_i)-\E[\zeta_i]$, the difference between its contribution target in Table~\ref{tab:targets} and its expected loss in Table~\ref{tab:composition}. The excess premiums are $(-1.0952,\,1.8571,\,-0.7619)$ under unawareness and $(-1.00,\,1.00,\,0.00)$ under discrimination-free pricing. The target welfare allocations, which we plot in Figure~\ref{fig:three-target-geometry}, are
\begin{align*}
\bar{\bm w}^{\mathrm{AF}}&=(0.1738,\,1.3222,\,0.7385),\\
\bar{\bm w}^{\mathrm{U}}&=(1.2690,\,-0.5349,\,1.5005),\\
\bar{\bm w}^{\mathrm{DF}}&=(1.1738,\,0.3222,\,0.7385).
\end{align*}
Each vector sums to $\nu(N)=2.2346$, because the excess premiums sum to zero. Under unawareness, employer 2's excess premium of $1.8571$ exceeds its reduction in risk loading of $1.3222$, so its target welfare is negative. The gaps in Table~\ref{tab:threeaudit} follow from $g_A=\nu(A)-\bar w(A)$ with the coalition values in Table~\ref{tab:coalitionvalues}.

\section{Proofs omitted from the main text}\label{app:proofs}

We prove the results of Section~\ref{sec:frontier}.

\begin{proof}[Proof of Proposition~\ref{prop:subsidysilhouette}]
We first prove the three representations. By \eqref{eq:subsidysilhouette} and \eqref{eq:subsidysimplex}, an allocation $\bm w$$\in\mathcal E_0$ belongs to $\mathcal S_\sigma$ if and only if some $\bm z\in\R^n$ satisfies
$$\bm z\ge\bm0,\qquad z(N)\le\sigma,\qquad \bm w+\bm z\in\mathcal P_\nu.$$
This is \eqref{eq:silhouetteprojection}. With $\bm y=\bm w+\bm z$, the last condition reads $\bm w=\bm y-\bm z$ with $\bm y\in\mathcal P_\nu$, so
$$\mathcal S_\sigma=\mathcal E_0\cap\left(\mathcal P_\nu\oplus(-Z_\sigma)\right),$$
which is \eqref{eq:silhouetteminkowski}.

To prove \eqref{eq:silhouettelifted}, let $\bm w\in\mathcal S_\sigma$, and let $\bm z\in Z_\sigma$ satisfy $\bm w+\bm z\in\mathcal P_\nu$. We assign the unspent budget to member $1$:
$$\bm z'=\bm z+\left(\sigma-z(N)\right)\bm e_1.$$
Then $\bm z'\in\Delta_\sigma$ and $\bm z'\ge\bm z$. Since every coalition constraint is a lower bound, we have, for every nonempty $A\subsetneq N$,
$$(\bm w+\bm z')(A)\ge(\bm w+\bm z)(A)\ge\nu(A).$$
Moreover, $(\bm w+\bm z')(N)=\nu(N)+\sigma$. By \eqref{eq:subsidizedcore}, $\bm w+\bm z'\in\mathcal P_\nu\cap\mathcal E_\sigma=\mathcal C^\sigma$, and therefore
$$\bm w=(\bm w+\bm z')-\bm z'\in\mathcal C^\sigma\oplus(-\Delta_\sigma).$$
Conversely, let $\bm w=\bm y-\bm z$ with $\bm y\in\mathcal C^\sigma$ and $\bm z\in\Delta_\sigma$. Then
$$w(N)=y(N)-z(N)=\nu(N)+\sigma-\sigma=\nu(N),$$
so $\bm w\in\mathcal E_0$. Since $\Delta_\sigma\subseteq Z_\sigma$ and $\bm w+\bm z=\bm y\in\mathcal P_\nu$, we obtain $\bm w\in\mathcal S_\sigma$. For one lifted welfare vector $\bm y\in\mathcal C^\sigma$, these allocations $\bm w$$=\bm y-\bm z$ form the fibre $\bm y-\Delta_\sigma$ in Figure~\ref{fig:subsidy-projection-simplex}.

We now prove the remaining properties. For $\sigma=0$, we have $Z_0=\{\bm0\}$, so by \eqref{eq:silhouetteminkowski},
$$\mathcal S_0=\mathcal E_0\cap\mathcal P_\nu=\mathcal C.$$
Let $\bm y\in\mathcal C^\sigma$. By zero normalization, $y_j\ge\nu(\{j\})=0$ for every $j\in N$, and therefore
$$0\le y_i=\nu(N)+\sigma-\sum_{j\ne i}y_j\le\nu(N)+\sigma,\qquad i\in N.$$
Hence $\mathcal C^\sigma$ is a bounded polyhedron, that is, a polytope. The simplex $\Delta_\sigma$ is also a polytope, so by \eqref{eq:silhouettelifted}, $\mathcal S_\sigma$ is the Minkowski sum of two polytopes and therefore a compact convex polytope. Since $\bm0\in Z_\sigma$, the set $\mathcal S_\sigma$ contains the core $\mathcal C$, which is nonempty because the game is balanced. Finally, if $0\le\sigma_1\le\sigma_2$, then $Z_{\sigma_1}\subseteq Z_{\sigma_2}$, so $\mathcal S_{\sigma_1}\subseteq\mathcal S_{\sigma_2}$ by \eqref{eq:silhouetteprojection}.
\end{proof}

\begin{proof}[Proof of Proposition~\ref{prop:symmetriccomparison}]
We first prove the $\ell^1$ inclusion. Let $\bm w=\bm c+\bm d$ with $\bm c\in\mathcal C$ and $\bm d\in D_1(2\sigma)$, and write $\bm d=\bm d^+-\bm d^-$. Since $d(N)=0$,
$$d^-(N)=d^+(N)=\frac12\lVert\bm d\rVert_1\le\sigma.$$
Set $\bm z=\bm d^-$. Then $\bm z\ge\bm0$ and $z(N)\le\sigma$, so $\bm z\in Z_\sigma$. Moreover, $w(N)=c(N)=\nu(N)$, and
$$\bm w+\bm z=\bm c+\bm d^+\ge\bm c.$$
Since $\bm c\in\mathcal P_\nu$ and every coalition constraint is a lower bound, $\bm w+\bm z\in\mathcal P_\nu$. Hence $\bm w\in\mathcal S_\sigma$. In Figure~\ref{fig:three-player-subsidy-bulge}, the purple top-up expansion $\mathcal C\oplus D_1(2\sigma)$ lies inside the orange silhouette $\mathcal S_\sigma$.

We next prove the $\ell^\infty$ inclusion. Let $r\ge0$ and $\bm d\in D_\infty(r)$, and let $k$ and $p$ be the numbers of negative and positive coordinates of $\bm d$. Each coordinate has absolute value at most $r$, so $d^-(N)\le kr$ and $d^+(N)\le pr$. Since $d^-(N)=d^+(N)$ and $k+p\le n$,
$$\frac12\lVert\bm d\rVert_1=d^-(N)\le\min\{k,p\}\,r\le\left\lfloor\frac n2\right\rfloor r.$$
Hence $D_\infty(r)\subseteq D_1(2\lfloor n/2\rfloor r)$. With $r=\sigma/\lfloor n/2\rfloor$ and the $\ell^1$ inclusion, we obtain
\[\mathcal C\oplus D_\infty\left(\frac{\sigma}{\lfloor n/2\rfloor}\right)\subseteq\mathcal C\oplus D_1(2\sigma)\subseteq\mathcal S_\sigma.\qedhere\]
\end{proof}

\begin{proof}[Proof of Proposition~\ref{prop:minimumsubsidy}]
Fix $\bm w\in\mathcal E_0$. We first show that the linear program \eqref{eq:minimumsubsidylp} has a finite optimal value. Let
$$G=\max_{\emptyset\ne A\subsetneq N}\max\left\{0,\nu(A)-w(A)\right\}$$
be the largest positive gap, and set $\bm z=G\one$. For every nonempty $A\subsetneq N$,
$$z(A)=|A|\,G\ge G\ge\nu(A)-w(A),$$
so $\bm z$ is feasible. The objective is bounded below by zero. Hence the linear program has an optimal solution, and $s_\nu(\bm w)$ is finite and nonnegative.

We next derive the dual. We attach a multiplier $\lambda_A\ge0$ to each constraint $\nu(A)-w(A)-z(A)\le0$. Since $\sum_{A\subsetneq N}\lambda_Az(A)=\sum_{i\in N}r_i(\bm\lambda)z_i$, the Lagrangian is
$$\sum_{i\in N}z_i+\sum_{A\subsetneq N}\lambda_A\left(\nu(A)-w(A)-z(A)\right)=\sum_{A\subsetneq N}\lambda_A\left(\nu(A)-w(A)\right)+\sum_{i\in N}\left(1-r_i(\bm\lambda)\right)z_i.$$
The infimum of the Lagrangian over $\bm z\ge\bm0$ is finite if and only if $r_i(\bm\lambda)\le1$ for every $i\in N$, and this infimum then equals $\sum_{A\subsetneq N}\lambda_A(\nu(A)-w(A))$. By strong linear-programming duality \citep[Chapter~4]{bertsimastsitsiklis1997}, we obtain \eqref{eq:minimumsubsidydual}.

Finally, we prove convexity and piecewise linearity. If $i\in A$, then every dual feasible $\bm\lambda$ satisfies
$$0\le\lambda_A\le r_i(\bm\lambda)\le1,$$
so the dual feasible set is a polytope. Let $\bm\lambda^1,\dots,\bm\lambda^J$ be its extreme points, which do not depend on $\bm w$. The maximum in \eqref{eq:minimumsubsidydual} is attained at an extreme point, so
$$s_\nu(\bm w)=\max_{j\in\{1,\dots,J\}}\sum_{A\subsetneq N}\lambda^j_A\left(\nu(A)-w(A)\right).$$
Hence $s_\nu$ is the maximum of finitely many affine functions of $\bm w$, and $s_\nu$ is convex and piecewise linear. The sublevel sets of $s_\nu$ are the subsidy silhouettes, which are therefore convex polytopes. In Figure~\ref{fig:exact-target-reach}, the target lies on the boundary of the sublevel set at $\sigma^\star=s_\nu(\bar{\bm w})$.
\end{proof}

\begin{proof}[Proof of Theorem~\ref{thm:frontier}]
We first prove \eqref{eq:frontierdistance}. Since $\mathcal S_\sigma\subseteq\mathcal E_0$ and $\bar{\bm w}\in\mathcal E_0$, every $\bm w\in\mathcal S_\sigma$ satisfies $w(N)=\bar w(N)$. By Section~\ref{sec:deviations}, such an allocation $\bm w$ belongs to $B_q(\bar{\bm w},\delta)$ if and only if $\lVert\bm w-\bar{\bm w}\rVert_q\le\delta$. Hence
$$B_q(\bar{\bm w},\delta)\cap\mathcal S_\sigma\ne\emptyset\iff\min_{\bm w\in\mathcal S_\sigma}\lVert\bm w-\bar{\bm w}\rVert_q\le\delta.$$
The minimum exists because $\mathcal S_\sigma$ is nonempty and compact by Proposition~\ref{prop:subsidysilhouette} and the norm is continuous. Taking the infimum over $\delta$ in \eqref{eq:frontierintersection} proves \eqref{eq:frontierdistance}, and the infimum is attained. In Figure~\ref{fig:implementation-frontier-path}, the smallest neighbourhood $B_\infty(\bar{\bm w},\delta)$ that meets $\mathcal S_\sigma$ touches $\mathcal S_\sigma$ at a closest point $\bm w_\sigma$.

We next prove that $\Phi_q(\sigma)$ equals the value of the linear program \eqref{eq:frontier}. Write $\bm w=\bar{\bm w}+\bm d$. By \eqref{eq:subsidysilhouette}, $\bm w\in\mathcal S_\sigma$ if and only if $d(N)=0$ and some $\bm z\in Z_\sigma$ satisfies $\bar{\bm w}+\bm d+\bm z\in\mathcal P_\nu$. By Definition~\ref{def:gap}, for every nonempty $A\subsetneq N$,
$$(\bar{\bm w}+\bm d+\bm z)(A)\ge\nu(A)\iff d(A)+z(A)\ge\nu(A)-\bar w(A)=g_A.$$
By \eqref{eq:frontierdistance}, $\Phi_q(\sigma)$ is therefore the smallest $\delta\ge0$ for which some $(\bm d,\bm z)$ satisfies $d(N)=0$, $\lVert\bm d\rVert_q\le\delta$, $\bm z\in Z_\sigma$ and these coalition constraints, which is the value of \eqref{eq:frontier}.

To prove \eqref{eq:frontierlifted}, we use \eqref{eq:silhouettelifted}. An allocation $\bm w=\bar{\bm w}+\bm d$ with $\bm d\in D_q(\delta)$ belongs to $\mathcal S_\sigma$ if and only if $\bm w=\bm y-\bm z$ for some $\bm y\in\mathcal C^\sigma$ and $\bm z\in\Delta_\sigma$, that is,
$$\bm y=\bar{\bm w}+\bm d+\bm z\in\mathcal C^\sigma\cap\left(\{\bar{\bm w}\}\oplus D_q(\delta)\oplus\Delta_\sigma\right).$$
Taking the infimum over $\delta$ proves \eqref{eq:frontierlifted}.

We now prove the properties of $\Phi_q$. By \eqref{eq:frontierintersection}, $\Phi_q\ge0$, and $\Phi_q$ is nonincreasing because the subsidy silhouettes are nested. Since $\mathcal S_0=\mathcal C$, we have $\Phi_q(0)=\operatorname{dist}_q(\bar{\bm w},\mathcal C)$ by \eqref{eq:frontierdistance}.

For convexity, let $\sigma_1,\sigma_2\ge0$ and $\theta\in[0,1]$, and let $(\delta_k,\bm d_k,\bm z_k)$ be an optimal solution of \eqref{eq:frontier} at budget $\sigma_k$, for $k\in\{1,2\}$. Set
$$(\delta_\theta,\bm d_\theta,\bm z_\theta)=\theta(\delta_1,\bm d_1,\bm z_1)+(1-\theta)(\delta_2,\bm d_2,\bm z_2),\qquad\sigma_\theta=\theta\sigma_1+(1-\theta)\sigma_2.$$
The linear constraints of \eqref{eq:frontier} hold for this combination at budget $\sigma_\theta$, and by the triangle inequality,
$$\lVert\bm d_\theta\rVert_q\le\theta\lVert\bm d_1\rVert_q+(1-\theta)\lVert\bm d_2\rVert_q\le\delta_\theta.$$
Hence the combination is feasible at budget $\sigma_\theta$, and
$$\Phi_q(\sigma_\theta)\le\delta_\theta=\theta\Phi_q(\sigma_1)+(1-\theta)\Phi_q(\sigma_2).$$

For piecewise linearity, we write the norm constraint as finitely many linear inequalities: $-\delta\le d_i\le\delta$ for every $i\in N$ if $q=\infty$, and $-u_i\le d_i\le u_i$ for every $i\in N$ with $u(N)\le\delta$ if $q=1$, where $\bm u\in\R^n$ is an auxiliary variable. The epigraph of $\Phi_q$ is then the projection onto $(\sigma,\delta)$ of a polyhedron, so the epigraph is a closed polyhedron. Hence $\Phi_q$ is a polyhedral convex function that is finite on $\R_+$, and $\Phi_q$ is therefore piecewise linear and continuous on $\R_+$ \citep[Section~19]{rockafellar1970}.

Finally, $\mathcal S_\sigma$ is closed and is the $\sigma$-sublevel set of $s_\nu$, so by \eqref{eq:frontierdistance},
\[\Phi_q(\sigma)=0\iff\bar{\bm w}\in\mathcal S_\sigma\iff s_\nu(\bar{\bm w})\le\sigma\iff\sigma\ge\sigma^\star.\qedhere\]
\end{proof}

\begin{proof}[Proof of Theorem~\ref{thm:frontierdual}]
We first derive the dual of \eqref{eq:frontier}. We attach a multiplier $\lambda_A\ge0$ to each constraint $g_A-d(A)-z(A)\le0$ and keep the constraints $\bm d\in D_q(\delta)$, $\bm z\in Z_\sigma$ and $\delta\ge0$ in the domain of minimization. Since
$$\sum_{A\subsetneq N}\lambda_A\,d(A)=\bm r(\bm\lambda)^\top\bm d\qquad\text{and}\qquad\sum_{A\subsetneq N}\lambda_A\,z(A)=\bm r(\bm\lambda)^\top\bm z,$$
the Lagrangian is
$$\delta+\sum_{A\subsetneq N}\lambda_Ag_A-\bm r(\bm\lambda)^\top\bm d-\bm r(\bm\lambda)^\top\bm z.$$
For fixed $\delta$, we have $D_q(\delta)=\delta D_q(1)$, so by \eqref{eq:loaddispersions},
$$\inf_{\bm d\in D_q(\delta)}\left(-\bm r(\bm\lambda)^\top\bm d\right)=-\delta\,\omega_q(\bm r(\bm\lambda)).$$
Since the loads are nonnegative, the supremum over $Z_\sigma$ is attained by paying $\sigma$ to a member with the largest load:
$$\sup_{\bm z\in Z_\sigma}\bm r(\bm\lambda)^\top\bm z=\sigma\,m(\bm\lambda).$$
Hence the infimum of the Lagrangian over $\bm d$ and $\bm z$ is
$$\delta\left(1-\omega_q(\bm r(\bm\lambda))\right)+\sum_{A\subsetneq N}\lambda_Ag_A-\sigma\,m(\bm\lambda).$$
The infimum over $\delta\ge0$ is finite if and only if $\omega_q(\bm r(\bm\lambda))\le1$, and this infimum then equals $\sum_{A\subsetneq N}\lambda_Ag_A-\sigma\,m(\bm\lambda)$. For $q\in\{1,\infty\}$, the domain of minimization is polyhedral, so by strong linear-programming duality \citep[Chapter~4]{bertsimastsitsiklis1997}, we obtain \eqref{eq:frontierdual}.

We next show that finitely many weightings suffice. We add a variable $t$ for the maximum member load and define
$$P_q:=\left\{(\bm\lambda,t):\bm\lambda\ge\bm0,\ \omega_q(\bm r(\bm\lambda))\le1,\ t\ge r_i(\bm\lambda)\text{ for every }i\in N\right\}.$$
The set $\{\bm a\in\R^n:\omega_q(\bm a)\le1\}$ is polyhedral for both norms. For $q=1$,
$$\{\bm a\in\R^n:\omega_1(\bm a)\le1\}=\{\bm a\in\R^n:a_i-a_j\le2\text{ for all }i,j\in N\}.$$
For $q=\infty$, the set is the projection onto $\bm a$ of the polyhedron
$$\left\{(\bm a,\theta,\bm u)\in\R^n\times\R\times\R^n:-u_i\le a_i-\theta\le u_i\text{ for every }i\in N,\ u(N)\le1\right\}.$$
Since $\bm r(\bm\lambda)$ is linear in $\bm\lambda$, the set $P_q$ is a polyhedron. The polyhedron $P_q$ contains no line. Indeed, if $(\bm\mu,s)$ and $-(\bm\mu,s)$ are both recession directions of $P_q$, then $\bm\mu\ge\bm0$ and $-\bm\mu\ge\bm0$, so $\bm\mu=\bm0$; then $s\ge r_i(\bm0)=0$ and $-s\ge0$, so $s=0$. Hence the set $V_q$ of vertices of $P_q$ is finite and nonempty, and $V_q$ does not depend on $\sigma$.

If $(\bm\lambda,t)\in P_q$ and $t>m(\bm\lambda)$, then $(\bm\lambda,t+\varepsilon)$ and $(\bm\lambda,t-\varepsilon)$ belong to $P_q$ for small $\varepsilon>0$, so $(\bm\lambda,t)$ is not a vertex. Every vertex therefore satisfies $t=m(\bm\lambda)$. For fixed $\bm\lambda$ and $\sigma\ge0$, the objective $\sum_{A\subsetneq N}\lambda_Ag_A-\sigma t$ is largest at the smallest feasible value $t=m(\bm\lambda)$, so the maximum in \eqref{eq:frontierdual} equals the maximum of this objective over $P_q$. This linear program over a pointed polyhedron has the finite value $\Phi_q(\sigma)$, so its maximum is attained at a vertex:
$$\Phi_q(\sigma)=\max_{(\bm\lambda,t)\in V_q}\left\{\sum_{A\subsetneq N}\lambda_Ag_A-\sigma t\right\}=\max_{(\bm\lambda,t)\in V_q}\left\{\sum_{A\subsetneq N}\lambda_Ag_A-\sigma\,m(\bm\lambda)\right\}.$$
Hence $\Phi_q$ is the maximum of finitely many affine functions of $\sigma$ with slopes $-m(\bm\lambda)$.

Finally, let $\bm\lambda^\star$ be an optimal weighting at a budget $\sigma$ in the interior of a linear piece of $\Phi_q$, and define
$$h(\sigma')=\sum_{A\subsetneq N}\lambda^\star_Ag_A-\sigma'm(\bm\lambda^\star),\qquad\sigma'\ge0.$$
By \eqref{eq:frontierdual}, $h\le\Phi_q$ on $\R_+$ and $h(\sigma)=\Phi_q(\sigma)$. An affine function that lies below $\Phi_q$ and coincides with $\Phi_q$ at an interior point of a linear piece has the slope of that piece. Hence the slope of $\Phi_q$ on this piece equals $-m(\bm\lambda^\star)$.
\end{proof}

\begin{proof}[Proof of Corollary~\ref{cor:singlecoalitionbound}]
Let $(\delta,\bm d,\bm z)$ be feasible for \eqref{eq:frontier}, and let $A\subsetneq N$ be nonempty. Since $\bm d\in D_q(\delta)$ and $\bm z\ge\bm0$, the definition \eqref{eq:loaddispersions} of $\omega_q$ implies
$$d(A)=\one_A^\top\bm d\le\delta\,\omega_q(\one_A),\qquad z(A)\le z(N)\le\sigma.$$
With the constraint $d(A)+z(A)\ge g_A$, we obtain
$$g_A\le\delta\,\omega_q(\one_A)+\sigma.$$
The vector $\one_A$ is not constant, so $\omega_q(\one_A)>0$, and therefore $\delta\ge(g_A-\sigma)/\omega_q(\one_A)$. This bound and $\delta\ge0$ hold for every feasible triple and every nonempty $A\subsetneq N$. Taking the minimum over feasible triples proves \eqref{eq:singlecoalitionbound}.
\end{proof}

\section{Regulatory target sets and nonunique loss allocations}\label{app:nonunique}

In the main text, we assume that the pricing authority prescribes one premium vector and that these premiums determine a single target welfare allocation. In this appendix, we relax both assumptions. We first let the authority accept a set of targets, and we then let the pool have several efficient loss allocations, which we illustrate with an Expected Shortfall example.

\subsection{Finite and polyhedral regulatory sets}\label{sec:regulatorysets}

A pricing authority could regard several premium vectors as acceptable since each one satisfies the same regulatory or operational requirements. For example, it could accept any premium vector that satisfies the discrimination-free pricing constraint. Each acceptable premium vector corresponds to a welfare allocation in $\mathcal E_0$. Let $R$ be the nonempty compact subset of $\mathcal E_0$ that contains the acceptable welfare targets. The authority may also permit a zero-sum deviation of radius $\delta$ from any point in $R$ so that every coalition stays in the pool. The target region is then given by $R\oplus D_q(\delta)$. The set $R$ is the authority's baseline target set, and we enlarge it by the tolerance set $D_q(\delta)$ to add flexibility around it.
\begin{equation}\label{eq:regulatoryfrontier}
\Phi_{R,q}(\sigma)
:=
\min
\left\{
\delta\ge0:
\mathcal S_\sigma
\cap
\left(R\oplus D_q(\delta)\right)
\ne\emptyset
\right\}.
\end{equation}
 Equivalently,
$$\Phi_{R,q}(\sigma) = \min_{\substack{\bm v\in R\\\bm w\in\mathcal S_\sigma}} \lVert\bm w-\bm v\rVert_q.$$
 When $R$ is polyhedral, $\Phi_{R,q}$ is obtained by adding the baseline target $\bm v$ to the decision variables of \eqref{eq:frontier}:
\begin{equation}\label{eq:regulatoryprogram}
\begin{aligned}
\Phi_{R,q}(\sigma)
=
\min_{\delta,\bm v,\bm d,\bm z}\quad
&\delta\\
\text{subject to}\quad
&\bm v\in R,\\
&d(A)+z(A)\ge\nu(A)-v(A),
&&A\subsetneq N,\\
&d(N)=0,\qquad \lVert\bm d\rVert_q\le\delta,\\
&\bm z\ge\bm0,\qquad z(N)\le\sigma,\qquad\delta\ge0.
\end{aligned}
\end{equation}
 If $R$ is a polytope, we apply the epigraph argument from the proof of Theorem \ref{thm:frontier} to \eqref{eq:regulatoryprogram} and obtain that $\Phi_{R,q}$ is finite, nonincreasing, convex and piecewise linear. When $R$ is finite, we solve the implementation frontier program \eqref{eq:frontier} at each point of $R$ and take the smallest value. We write $\Phi_q(\sigma;\bm v)$ for the implementation frontier of the target $\bm v$ and obtain $\Phi_{R,q}(\sigma) = \min_{\bm v\in R} \Phi_q(\sigma;\bm v)$.

For finite $R$, the pointwise minimum $\min_{\bm v\in R}\Phi_q(\sigma;\bm v)$ is finite, nonincreasing, continuous and piecewise linear. If $R$ is nonconvex, the minimizer may switch from one part of $R$ to another as the budget changes. The pointwise minimum of the target-specific implementation frontiers may then fail to be convex, and the reduction in tolerance from an additional dollar of subsidy may increase with the budget.

\subsection{Transfer equivalence and loss allocation flexibility}\label{sec:allocationflexibility}

The inf-convolution can have several minimizers. Two efficient loss allocations are transfer equivalent when they differ only by deterministic side payments that sum to zero. Coalition costs do not depend on which efficient loss allocation the members use, so the game $\nu$ and its core stay the same. The target welfare allocation, however, can change with the loss allocation. For $\bm Y\in\Opt(X)$, the target transfer is $\bar\pi_i(\bm Y):=\eta(\zeta_i)-\E[Y_i]$, and by \eqref{eq:welfare} the target welfare of member $i$ is $\rho_i(\zeta_i)-\eta(\zeta_i)-\Pi_i(Y_i)$, where $\Pi_i(Y_i):=\rho_i(Y_i)-\E[Y_i]$ is the risk loading of member $i$'s retained share. We call it the retained loading of member $i$. By cash additivity, transfer-equivalent allocations have the same retained loadings and hence the same target, while other efficient allocations can give different targets. We collect the retained loading vectors in
$$\mathcal L:=\{(\Pi_i(Y_i))_{i\in N}:\bm Y\in\Opt(X)\}\subseteq\R^n.$$
 Under Assumption~\ref{ass:standing}, each $\rho_i$ dominates the expectation \citep[Appendix~A]{filipovicsvindland2008}, so every $\bm\ell\in\mathcal L$ satisfies $\bm\ell\ge\bm0$ and $\ell(N)=C(N)-\E[X]$. The set $\mathcal L$ is therefore bounded. When $\mathcal L$ is closed, the attainable targets form the compact regulatory set
$$R_{\eta}:=\{(\rho_i(\zeta_i)-\eta(\zeta_i)-\ell_i)_{i\in N}:\bm\ell\in\mathcal L\}\subseteq\mathcal E_0,$$
 and if the members may choose among the efficient allocations, the implementation frontier is $\Phi_{R_{\eta},\infty}$ from \eqref{eq:regulatoryfrontier}. When $\mathcal L$ is a polytope, so is $R_{\eta}$, and this frontier is convex and piecewise linear by Appendix~\ref{sec:regulatorysets}.

\subsection{Actuarially fair pricing under Expected Shortfall}\label{sec:tiesexample}

We illustrate allocation flexibility with Expected Shortfall and actuarially fair premiums. For an integrable loss $Y\in L^1(\Omega,\mathcal F,\P)$ and a level $\alpha\in(0,1)$, define
$$\operatorname{VaR}_\alpha(Y):=\inf\{y\in\R:\P(Y\le y)\ge\alpha\},
\qquad
\operatorname{ES}_\alpha(Y):=\frac{1}{1-\alpha}\int_\alpha^1\operatorname{VaR}_u(Y)\,\d u.$$
 Three members have independent losses $\zeta_1\sim\operatorname{Gamma}(12,1/6)$ and $\zeta_2,\zeta_3\sim\operatorname{Gamma}(5,1)$ in the shape--scale parameterization, and they evaluate their retained losses with $\rho_1=\operatorname{ES}_{0.80}$ and $\rho_2=\rho_3=\operatorname{ES}_{0.95}$. The pricing authority sets the actuarially fair target premiums $\eta(\zeta_i)=\E[\zeta_i]$, which equal $2$, $5$ and $5$. Because Expected Shortfall exceeds the mean for every nonconstant loss, these risk-neutral premiums may fail the participation test. Let $X=\zeta_1+\zeta_2+\zeta_3$ and $\kappa=\operatorname{VaR}_{0.80}(X)\approx14.57$. By \citet[Theorem~4.4]{wangwei2020}, every allocation
\begin{equation}\label{eq:tiesallocations}
 (X_1,X_2,X_3)=\left((X-\kappa)^++a_1(X\wedge \kappa),\ a_2(X\wedge \kappa),\ a_3(X\wedge \kappa)\right)
\end{equation}
 with $\bm a\ge\bm0$ and $a_1+a_2+a_3=1$ attains the inf-convolution. Member 1 bears the loss above $\kappa$, and all three members assess the capped loss $X\wedge\kappa$ at the same amount $\kappa$, so the total cost does not depend on the split $\bm a$ of this loss. Over this family, the retained loadings form the polytope
$$\mathcal L_0=\left\{(1.811+3.018a_1,\ 3.018a_2,\ 3.018a_3):\bm a\ge\bm0,\ a_1+a_2+a_3=1\right\}\subseteq\mathcal L,$$
 and the actuarially fair targets form the target simplex
\begin{equation}\label{eq:tieswelfare}
 \bm w(\bm a)=\left(-0.9457-3.018a_1,\ 5.668-3.018a_2,\ 5.668-3.018a_3\right).
\end{equation}
 Under every target in \eqref{eq:tieswelfare}, member 1 receives a welfare of at most $-0.9457$, so the singleton $\{1\}$ blocks all of them. Without a subsidy, the smallest $\ell^\infty$ distance from this simplex to the core is member 1's smallest shortfall, $0.9457$, which attains the lower bound of Corollary~\ref{cor:singlecoalitionbound} for $A=\{1\}$ at $\sigma=0$. Since $\Opt(X)$ may contain other efficient loss allocations, this value is only an upper bound on the zero-subsidy implementation frontier when members may choose any efficient loss allocation.

\end{document}